\documentclass{article}
\def\isarxiv{1}
\newcommand{\fcp}{LCP}
\newcommand{\fcpfull}{Lightning Context Parallel}
\newcommand{\figprefix}{lcp}

\usepackage{microtype}
\usepackage{graphicx}
\usepackage{subfigure}
\usepackage{booktabs}
\usepackage{amsmath}
\usepackage{xcolor}
\usepackage{enumitem}
\usepackage{hyperref}

\newcommand{\theHalgorithm}{\arabic{algorithm}}

\PassOptionsToPackage{noend}{algorithmic}
\ifdefined\isarxiv
  \usepackage[accepted]{mlsys2025}
  \makeatletter
  \renewcommand{\Notice@String}{Preprint.}
  \makeatother
  \hypersetup{pdfsubject={Preprint}}
\else
  \usepackage{mlsys2025}
\fi
\usepackage{newtxtext,newtxmath}

\usepackage{algorithm}
\usepackage{algorithmic}

\newcommand{\ROLE}[1]{\item[]\hspace{-\algorithmicindent}\textit{#1:}}
\usepackage{etoolbox}
\makeatletter\patchcmd{\@makecaption}{\vskip 10pt}{\vskip 0pt}{}{}\makeatother
\makeatletter\def\subsection{\@startsection{subsection}{2}{\z@}{-0.02in}{0.01in}{\normalsize\bf\raggedright}}\makeatother

\graphicspath{{figures/}}

\providecommand{\fcp}{FCP}
\providecommand{\fcpfull}{Flash Context Parallel}
\providecommand{\figprefix}{fcp}

\newcommand{\figimg}[1]{figures/images/\figprefix_#1.pdf}
\ifdefined\isarxiv
  \newcommand{\eestreammax}{28\%}
  \newcommand{\eellmrange}{4--17\%}
\else
  \newcommand{\eestreammax}{28\%}
  \newcommand{\eellmrange}{4--14\%}
\fi

\mlsystitlerunning{\fcpfull}

\usepackage{listings}
\lstdefinelanguage{diff}{
  morecomment=[f][\color{green!45!black}]{+},
  morecomment=[f][\color{red!70!black}]{-},
  morecomment=[f][\color{blue!70!black}]{@@},
  morecomment=[f][\color{black!55}\bfseries]{diff},
  morecomment=[f][\color{black!55}]{index},
}
\begin{document}

\twocolumn[
\mlsystitle{\fcpfull}

\begin{mlsysauthorlist}
\mbox{\bf Aryan V S}\quad
\mbox{\bf Guande He}\quad
\mbox{\bf Tianpei Gu}\quad
\mbox{\bf Nan Liu}\quad
\mbox{\bf Chris Rockwell}\quad
\mbox{\bf Yanke Song}\quad
\mbox{\bf Xun Huang}

\vspace{4pt}
Roblox

\vspace{2pt}
{\small\ttfamily \{avs, ghe, tgu, nanliu, crockwell, yankesong, xhuang\}@roblox.com}
\end{mlsysauthorlist}

\mlsyskeywords{Attention, Context Parallelism, GPU Kernels, Inference}

\vskip 0.3in

\begin{abstract}
Context parallelism (CP) scales attention to long sequences by sharding the sequence across GPUs and exchanging queries, keys, values, or partial outputs between them. Existing implementations keep the attention kernel unchanged and exchange data through separate collectives and layout copies, which leaves the kernel waiting on transfers or competing with collectives for streaming multiprocessors when overlapped on another stream. We present \fcpfull{} (\fcp{}), which fuses this communication into a single FlashAttention-4 kernel supporting Ulysses, K/V all-gather, pass-Q, and unified CP algorithms. In each thread block, a warp unused by FlashAttention-4 copies Q, K, and V over NVLink into peer GPUs in the layout attention expects, while the compute warps attend to blocks as they arrive. In algorithms where a GPU computes attention for another GPU's tokens, the kernel writes finished output tiles back to that peer's memory and merges partial outputs in-kernel. This eliminates separate collectives and intermediate layout copies while keeping all streaming multiprocessors dedicated to attention. Across bidirectional, streaming, causal prefill, and chunked prefill workloads on 2, 4, and 8 NVIDIA B200 GPUs, \fcp{} achieves 1.12$\times$, 1.23$\times$, and 1.39$\times$ geometric-mean kernel speedups over the fastest of 13 open-source CP libraries. In vLLM-Omni, SGLang, and FastFrames, \fcp{} reduces transformer forward-pass latency by up to 15\% on bidirectional video, \eestreammax{} on streaming video, 35\% on image diffusion, and \eellmrange{} on LLM prefill.

\smallskip\noindent\textbf{Project Page:} \url{https://a-r-r-o-w.github.io/lightning-context-parallel/}
\end{abstract}
]

\section{Introduction}

FlashAttention~\cite{dao2022flashattention} computes exact attention without materializing the full matrix of attention scores. It processes Q, K and V in tiles that fit in on-chip memory and combines partial outputs across K/V blocks with an online softmax~\cite{milakov2018online}. Its memory use is linear in sequence length. Later versions~\cite{dao2024flashattention2,shah2024flashattention3} were rebuilt for newer GPUs, and FlashAttention-4 (FA4) reaches 1613 TFLOPS on a Blackwell B200~\cite{zadouri2026flashattention4}. Language models now accept contexts of a million tokens~\cite{gemini2024}. Image and video models reach long sequences quickly, because every image or video frame becomes thousands of tokens. A 1664$\times$928 image in Qwen-Image~\cite{wu2025qwenimage} is 6{,}032 tokens, and five seconds of 720p video in Wan~\cite{wan2025} is 75{,}600 tokens. Interactive and streaming video models such as LingBot-World~\cite{lingbot2026}, Matrix-Game 2.0~\cite{he2025matrixgame2} and Self Forcing~\cite{huang2025selfforcing} attend over a KV cache of past frames under a real-time latency target. Because attention scales quadratically with sequence length, it dominates runtime at these lengths, and a single GPU is too slow even with FA4.

Context parallelism (CP), also called sequence parallelism, shards the tokens of a sequence across GPUs. CP algorithms differ in what the GPUs exchange and in how they overlap the exchange with computation. Ring attention keeps the queries in place and passes keys and values around a ring of GPUs~\cite{li2023sequence,liu2024ring}, with load-balanced variants for causal masks~\cite{brandon2023striped,li2024distflashattn}. DeepSpeed-Ulysses~\cite{jacobs2023deepspeed} instead uses all-to-all exchanges to switch from a split over tokens to a split over heads. It cannot use more GPUs than there are heads. Unified Sequence Parallelism (USP)~\cite{fang2024usp} combines the two, with Ulysses inside groups of GPUs and a ring across groups. CP is now standard in training large models such as Llama~3~\cite{grattafiori2024llama3} and Movie Gen~\cite{polyak2024moviegen}, and is built into frameworks including Megatron-Core, PyTorch, xDiT, vLLM and TensorRT-LLM~\cite{megatroncp,pytorchcp,fang2024xdit,vllmcp,trtllm2026visualgen}.

These methods treat attention as a black box. They exchange data with collectives before and after an unmodified attention kernel, with layout copies in between. Overlapping the exchange on separate CUDA streams hides only part of its cost. On an 8-GPU bidirectional video call (40 heads, 32{,}760 tokens), the fastest existing library still adds 35\% overhead over FA4 alone.

\fcp{} instead moves communication inside the attention kernel. FA4 assigns fixed roles to 15 of the 16 warps in a thread block and leaves one unused. \fcp{} repurposes that warp to copy Q, K, or V blocks over NVLink to peer GPUs in the layout attention expects, while the remaining warps compute attention on incoming blocks. Whenever an algorithm has a GPU compute attention for another GPU's tokens (Ulysses, pass-Q, and their hybrids), the kernel writes each finished output tile to that peer's memory and merges partial outputs in-kernel instead of running a separate collective afterward. On the same 8-GPU call, \fcp{} stays within 3.6\% of FA4 alone (\S\ref{sec:unified}).

Our contributions are:
\begin{enumerate}[nosep,leftmargin=*]
\item \textbf{Communication inside the attention kernel.} Peer-to-peer transfers, remote output stores, and partial-output merges all run inside a single FA4 kernel, eliminating separate collectives and intermediate layout copies (\S\ref{sec:design}).
\item \textbf{One kernel for many CP algorithms.} The same mechanism implements Ulysses, K/V all-gather, pass-Q and two unified algorithms that combine head-wise and sequence-wise parallelism (\S\ref{sec:allkv}--\S\ref{sec:unified}).
\item \textbf{Faster than existing CP libraries.} On 8 B200 GPUs, the geometric-mean speedup of \fcp{} over the fastest baseline on each shape is 1.39$\times$: 1.25$\times$ on bidirectional attention, 1.58$\times$ on streaming attention, 1.20$\times$ on causal prefill and 1.50$\times$ on chunked prefill. The geometric-mean speedup grows with the number of GPUs in all four classes (\S\ref{sec:eval}). In SGLang, vLLM-Omni and FastFrames, \fcp{} cuts forward-pass latency by up to 15\% on bidirectional video, \eestreammax{} on streaming video, 35\% on image diffusion and \eellmrange{} on LLM prefill (\S\ref{sec:eval-e2e}).
\end{enumerate}

\section{Background}
\label{sec:bg}

\vspace{1mm}

\subsection{Attention and online softmax}
\label{sec:bg-attn}

\vspace{1mm}

For one head with queries $Q$, keys $K$ and values $V$, attention computes $O = \mathrm{softmax}(QK^\top / \sqrt{d})\, V$. FlashAttention~\cite{dao2022flashattention} processes the keys in blocks and never writes the score matrix to memory. For each query row it keeps a running maximum $m$ and a running sum $\ell$ of exponentials, and rescales the partial output whenever $m$ grows. After the last block, each row is summarized by its log-sum-exp (LSE) $L = m + \log \ell$.

The log-sum-exp lets us combine attention over disjoint sets of keys exactly. Given normalized outputs $O_1$ and $O_2$ with log-sum-exps $L_1$ and $L_2$, the output over both sets is
\setlength{\abovedisplayskip}{4pt}\setlength{\belowdisplayskip}{4pt}
\begin{equation}
O = e^{L_1 - L}\, O_1 + e^{L_2 - L}\, O_2, \quad L = \log\big(e^{L_1} + e^{L_2}\big). \label{eq:merge}
\end{equation}
Context-parallel algorithms that split the keys of each query across GPUs use this merge.

\subsection{FlashAttention-4 on Blackwell}
\label{sec:bg-fa4}

\begin{figure*}[t]
\centering
\includegraphics[width=\textwidth]{\figimg{cta}}
\caption{Warp activity of one CTA on GPU 0 for a bidirectional call with 40 heads and 32{,}760 tokens on 8 GPUs. Top: \fcp{} with Ulysses. Bottom: FA4 on the same 5 heads of one GPU with no communication. In \fcp{}, warp 15 sends Q, K and V to the other GPUs. The load warp waits for data from other GPUs only at the start. In steady state the softmax warps are as busy as in FA4. The figure shows the order of events in each warp.}
\label{fig:fa4}
\end{figure*}

On a Blackwell B200 (148 SMs), BF16 tensor-core throughput per SM is 2$\times$ that of Hopper, whereas the exponential units and shared-memory bandwidth did not scale at the same rate. As a result, softmax exponentials and shared-memory traffic can take roughly as long as the matrix multiplies~\cite{zadouri2026flashattention4}. Blackwell also introduces 256 KB of tensor memory (TMEM) per SM to store matrix-multiply-accumulate (MMA) accumulators.

FA4 is designed around these constraints. Each CTA (cooperative thread array, or thread block) processes 256 query rows as two 128-row tiles ($H$ and $L$ in Figure~\ref{fig:fa4}) and iterates over keys in 128-row blocks, using TMEM to hold both tiles' accumulators so softmax on one tile can overlap with MMAs on the other. Its 16 warps form four 128-thread warpgroups with fixed roles:
\begin{itemize}[nosep,leftmargin=*]
\item Warp 14 loads Q once, then each K and V block into a ring of shared-memory buffers using the Tensor Memory Accelerator (TMA).
\item Warp 12 issues the MMAs: $S = QK^\top$ for each tile into TMEM, then $O \mathrel{+}= PV$.
\item Warps 0--3 and 4--7 are the two softmax warpgroups, one per tile. Each thread owns one row. It reads its scores from TMEM, updates the row maximum and sum, computes the exponentials, and writes $P$ back into TMEM over the scores.
\item Warps 8--11 are the correction warpgroup. They rescale $O$ in TMEM when the row maximum grows, and divide by the row sum at the end.
\item Warp 13 is the epilogue, which stores $O$ to global memory.
\item Warp 15 has no work.
\end{itemize}
To further reduce softmax overhead, FA4 skips most rescales by letting the running maximum lag, and can compute part of the exponentials with polynomial approximations on the fused-multiply-add (FMA) units.

Each CTA occupies an entire SM: at head dimension 128, the two $S$ and two $O$ tiles consume all 512 columns of TMEM, and its 512 threads use all 64K 32-bit registers of the SM (set per warpgroup via \texttt{setmaxnreg}). In the \fcp{} run of Figure~\ref{fig:fa4}, each softmax thread has 192 registers, each correction thread has 80, and each thread in warps 12--15 (load, MMA, epilogue, and the communication warp 15) has 48.

\subsection{NVLink and symmetric memory}
\label{sec:bg-nvlink}

Within a node, the 8 B200 GPUs connect through NVSwitch over 18 NVLink 5 links each, providing 900 GB/s of unidirectional bandwidth per GPU. PyTorch symmetric memory allocates equal-sized buffers across a group of GPUs and maps them into every peer's address space, allowing a kernel to write into a peer's buffer with ordinary store instructions. With NVLink SHARP (NVLS) multicast, the NVSwitch broadcasts a single store to every GPU in the group.

Before reading data written by a peer, a GPU must verify that the transfer has completed. The writer stores a block and sets a flag with a release operation, while the reader polls that flag with acquire loads until the block is visible to ordinary loads. Both operations use system scope, which covers all GPU and CPU threads in the PTX memory model~\cite{nvidiaptx}. Because TMA reads memory through a separate async proxy path, the reader also issues a proxy fence before loading the block with TMA.

\subsection{Attention in video generation}
\label{sec:bg-video}
Video diffusion models such as Wan~\cite{wan2025} run attention on latent video compressed by a VAE ($4\times$ in time and $8\times$ in height and width), with each $2\times 2$ latent patch forming one token. A latent frame has 1{,}560 tokens at 480p ($480\times 832$), 3{,}600 at 720p, and 8{,}160 at 1080p (padded to $1088\times 1920$). Five seconds at 16 fps (81 frames) gives 21 latent frames. In bidirectional models, every token in the clip attends to every other token. Streaming models such as MAGI-1~\cite{magi1} and LingBot-World~\cite{lingbot2026} generate one block of latent frames at a time. Each new block attends to itself and to a KV cache of earlier frames, often capped to a sliding window, so attention has a few thousand queries and many more keys.

\subsection{Context-parallel algorithms}
\label{sec:bg-cp}

With $N$ GPUs, each GPU holds $S/N$ tokens of Q, K and V for all $H$ heads. The algorithms differ in which tensors they move between GPUs.

\begin{itemize}[nosep,leftmargin=*]
\item \textbf{Ulysses}~\cite{jacobs2023deepspeed} exchanges QKV with an all-to-all. Each GPU then holds all $S$ tokens for $H/N$ of the heads. Each GPU runs attention as normal on its subset of heads, then a second all-to-all returns O. When $N$ does not divide $H$, heads split unevenly across GPUs and load becomes imbalanced.
\item \textbf{Ring attention}~\cite{liu2024ring} keeps each GPU's queries in place and passes K/V around a ring of GPUs for $N-1$ steps, overlapping each step with attention on the block already received. For causal attention, the tokens are split into $2N$ chunks where GPU $r$ holds chunks $r$ and $2N-1-r$, balancing the work~\cite{grattafiori2024llama3,ringflashattn}.
\begin{itemize}[nosep,leftmargin=*]
\item \textbf{K/V all-gather} computes the same result without the ring. Every GPU gathers the full K/V, then attends its own $S/N$ queries to all $S$ keys. Llama~3 is trained with this form~\cite{grattafiori2024llama3}.
\end{itemize}
\item \textbf{Pass-Q}~\cite{yang2025metacp} does the opposite of ring: K and V stay in place and Q moves. Each GPU attends the queries it receives to its local K/V, then sends the partial outputs and log-sum-exps back to the GPU that owns the queries, which merges them with Eq.~\ref{eq:merge}. This helps when a small block of new queries attends to a long KV cache (\S\ref{sec:feeds}).
\item \textbf{Unified} combines Ulysses with the others in a nested manner~\cite{fang2024usp}: Ulysses within groups of $u$ GPUs, and ring attention, K/V all-gather or pass-Q across the $N/u$ groups. USP pairs Ulysses with ring attention.
\end{itemize}

\section{Motivation}
\label{sec:feeds}

Table~\ref{tab:feeds} compares per-GPU link transfer time against FA4 compute on two 8-GPU video calls, using our measured peak SM-to-peer store rate of 570\,GB/s. On the bidirectional call, communication alone for K/V all-gather and pass-Q takes nearly half as long as FA4 attention, and on the streaming call K/V all-gather communication takes nearly three times as long as attention. Ulysses transfers the least data for bidirectional attention, whereas pass-Q transfers the least for streaming.

\begin{table}[t]
\centering
\small
\caption{Per-GPU receive volume and link transfer time at 570\,GB/s on 8 B200s (40 heads, $d=128$, BF16) for a bidirectional call ($S=32{,}760$) and a streaming call ($Q=3{,}600$, $KV=43{,}200$).}
\label{tab:feeds}
\vspace{6pt}
\setlength{\tabcolsep}{7pt}
\renewcommand{\arraystretch}{1.15}
\begin{tabular}{lrrrr}
\toprule
 & \multicolumn{2}{c}{Bidirectional} & \multicolumn{2}{c}{Streaming} \\
\cmidrule(lr){2-3}\cmidrule(lr){4-5}
 & MB & ms & MB & ms \\
\midrule
Ulysses & 147 & 0.26 & 105 & 0.18 \\
K/V all-gather & 587 & 1.03 & 774 & 1.36 \\
Pass-Q & 592 & 1.04 & 65 & 0.11 \\
\midrule
FA4 attention only & & 2.28 & & 0.46 \\
\bottomrule
\end{tabular}
\end{table}

In practice, existing libraries are slower than Table~\ref{tab:feeds} suggests. DeepSpeed-Ulysses runs collectives and layout copies sequentially before and after FA4. TensorRT-LLM's asynchronous Ulysses transfers inputs over symmetric memory with copy engines, but the attention kernel still waits for all inputs before starting. The output exchange then runs after attention finishes. On the bidirectional call, the fastest existing library adds 35\% over FA4 alone. Fusing communication into FA4 brings that overhead down to 3.6\%.

\section{Design}
\label{sec:design}

\fcp{} runs each attention call as one FA4 forward kernel. Its receive buffers are allocated once per layer shape in symmetric memory and reused across calls.

\subsection{Fused Ulysses}
\label{sec:ulysses}

To fuse Ulysses into FA4 (Algorithms~\ref{alg:send} and~\ref{alg:recv}), each GPU splits its Q, K, and V into single-head blocks: 128 rows for K or V, and 32 rows for Q so four warps can copy a query tile in parallel. Each CTA's communication warp (warp 15) claims blocks from a per-GPU counter with an atomic add (\S\ref{sec:protocol}), copies each block into the destination GPU's buffer, and increments its arrival flag. The load warp waits on this flag before loading the block. Instead of using the epilogue warp, the correction warps write each finished output tile directly to the owning GPU's buffer. When $N$ does not divide $H$, GPUs take $\lfloor H/N\rfloor$ or $\lceil H/N\rceil$ heads. Under grouped-query attention (GQA), each GPU receives only the K/V heads its query heads use.

Input blocks arrive in the layout the receiver's attention expects and output tiles are written directly in the layout expected by their owning GPU. This avoids layout copies and the second all-to-all. Before the first Q tile arrives, a softmax or correction warp helps copy one block. Each GPU processes its own rows and K/V blocks first, followed by peer blocks in send order, waiting at most once per peer GPU for K/V arrival. To ensure every peer finishes writing its output tiles before the kernel exits, each GPU keeps an output counter. Because GPUs can launch different numbers of CTAs, each GPU contributes a fixed total of $2^{20}$ to every output counter, split across its CTAs in integer shares (an arbitrary constant chosen large enough to exceed the CTA count without overflowing the counter). CTA 0's communication warp waits until the local counter reaches $N\cdot 2^{20}$ before exiting. All flags and counters use system-scope release and acquire operations (Appendix~\ref{sec:memorder}).

\begin{algorithm}[!t]
\caption{Sending, in each CTA of \fcp{} call $e$. Calls on the same buffers use increasing values for $e = 1, 2, \dots$ Algorithms: U is Ulysses, AG is K/V all-gather, PQ is pass-Q, and UN is Uly$\times$PQ with $1 < u < N$.}
\label{alg:send}
\small
\begin{algorithmic}[1]
\ROLE{Communication warp}
\IF{this is CTA 0}
\STATE reset the counters of call $e+1$
\ENDIF
\STATE wait for the helper copies (Algorithm~\ref{alg:recv}, line~1)
\STATE publish each block that the helpers copied
\WHILE{$b \gets$ atomicAdd(block counter, 1) $<$ \#blocks}
\STATE $p \gets$ the GPU that needs $b$
\IF{the slot of $b$ on $p$ is in use}
\STATE wait until $p$ frees it \COMMENT{bounded K/V buffer}
\ENDIF
\IF{PQ}
\STATE store $b$ to all GPUs with 16-byte multicast stores
\ELSE
\STATE copy $b$ to $p$ with 16-byte stores
\ENDIF
\STATE publish $b$
\IF{split-KV, own tiles done, CTAs waiting}
\STATE \textbf{break}
\ENDIF
\ENDWHILE
\IF{CTA 0, not AG and no in-kernel merge}
\STATE wait until o\_done $\ge N\cdot 2^{20}$
\ENDIF
\ROLE{Publish $b$ to $p$}
\IF{$b$ is a Q block}
\STATE add 1 to flag$_p[b]$ with release \COMMENT{PQ: fence, then all GPUs}
\ELSE
\STATE fence; add 1 to flag$_p[b]$ and to kv\_count$_p$
\ENDIF
\end{algorithmic}
\end{algorithm}
\begin{algorithm}[!t]
\caption{Receiving, in each CTA of \fcp{} call $e$. Lines marked FA4 are unchanged. A block that receives $n_b$ copies per call is complete when its flag reaches $e\,n_b$, because flags are not reset between calls.}
\label{alg:recv}
\small
\begin{algorithmic}[1]
\ROLE{Softmax and correction warps, before the first tile}
\STATE if the first tile's Q is missing, copy one block \COMMENT{tuned per shape}
\ROLE{Load warp, for each tile}
\IF{U, PQ or UN}
\STATE wait until flag$[b] \ge e\,n_b$ for each Q block $b$
\STATE proxy fence
\ENDIF
\STATE TMA load Q \COMMENT{FA4}
\FOR{each K/V block $b$: local blocks, then own rows, then each peer's rows in send order}
\IF{$b$ is from a new peer $p$ and not all K/V seen}
\STATE if kv\_count $<$ \#K/V: wait until flag$[b'] \ge e\,n_{b'}$ for all $b'$ from $p$ \COMMENT{causal AG/cache: only $b$}
\STATE else: mark all K/V seen
\STATE proxy fence
\ENDIF
\STATE TMA load $b$ \COMMENT{FA4}
\ENDFOR
\ROLE{MMA, softmax and correction warps}
\STATE main loop \COMMENT{FA4}
\ROLE{Correction warps, for each tile}
\IF{split-KV}
\STATE write partial O and LSE locally \COMMENT{epilogue warp, FA4}
\IF{this is the last split of the tile}
\STATE merge, store O to its owner \COMMENT{softmax warps}
\STATE if not AG: fence; add its share to all o\_done
\ENDIF
\ELSE
\STATE store O to the GPU that owns its rows
\STATE \quad\COMMENT{PQ, UN: also LSE. AG: local}
\ENDIF
\STATE if bounded K/V buffer: free the slot of the tile
\ROLE{Correction warps, after the last tile}
\IF{not AG and no split-KV}
\STATE fence; add this CTA's share to o\_done on every GPU
\ENDIF
\ROLE{In-kernel merge, in PQ or UN without split-KV}
\STATE \textit{(softmax warps of the last CTAs)}
\STATE wait until o\_done $\ge N\cdot 2^{20}$
\STATE merge the $N$ partial outputs with Eq.~\ref{eq:merge}
\end{algorithmic}
\end{algorithm}

\textbf{Split-KV.} When the number of query tiles is small relative to 148 SMs, FA4 splits each tile's keys across $s$ CTAs and merges their partial outputs in a second kernel, as in Flash-Decoding~\cite{dao2023flashdecoding}. \fcp{} uses $s \le 4$ and merges the FP32 partials inside the same kernel. Each split increments a per-tile counter when done. The last split merges the partials with its 8 softmax warps using Eq.~\ref{eq:merge}, writes the BF16 output to the owning GPU's buffer, and updates the output counters. On the first call for a new shape, \fcp{} benchmarks the candidate split counts and helper-warp choices across all GPUs and keeps the setting with the lowest worst-GPU latency.

\begin{figure*}[t]
\centering
\includegraphics[width=\textwidth]{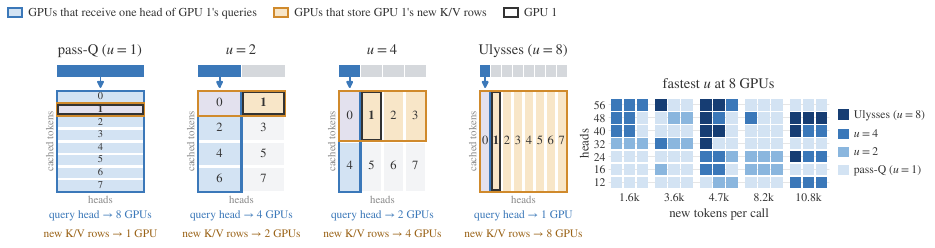}
\caption{Left: Uly$\times$PQ on 8 GPUs for group sizes $u = 1, 2, 4, 8$ from GPU 1's view ($u=1$ is pass-Q, $u=8$ is Ulysses). Each rectangle shows the KV cache (tokens vertical, heads horizontal), partitioned into one cell per GPU and one group per row. One head of GPU 1's queries travels down its column (blue), with partial outputs returned to GPU 1 for merging, while GPU 1's new K/V rows travel along its row (orange). Right: fastest $u$ on each 8-GPU streaming shape with cache append, grouped by new tokens per call across 3, 6, and 12 cached latent frames.}
\label{fig:unified}
\end{figure*}

\subsection{Fused K/V all-gather}
\label{sec:allkv}
In K/V all-gather, each GPU keeps its Q and O local and sends all heads of its K and V rows to every peer. The load warp waits only on K/V arrival flags, and no output counter is needed. With a causal mask, rows use the zigzag split of \S\ref{sec:bg-cp}. For long sequences where holding all heads' K/V buffers would exceed available memory, each GPU allocates a bounded pool of head buffers. Senders wait for a free slot, which the correction warps release once all tiles of a head finish, and head-major tile scheduling prevents deadlock even when launched CTAs exceed 148 SMs.

\subsection{Fused pass-Q}
\label{sec:passq}
Pass-Q keeps K and V in place (useful for a persistent KV cache): each GPU sends its queries to all peers and attends every query to its local K and V. With a causal mask, token $t$ is assigned to GPU $t \bmod N$ for both queries and keys so each GPU holds keys across the full sequence and does a balanced share of work. The communication warps multicast each Q block to all GPUs with \texttt{multimem.st}, followed by a system-scope fence and relaxed flag updates on every GPU. The correction warps write each tile's partial O and LSE into the query owner's reserved slot, and the owner merges its $N$ slots in-kernel using Eq.~\ref{eq:merge}.

\subsection{Fused unified algorithms}
\label{sec:unified}
Unified algorithms nest Ulysses inside another CP algorithm (\S\ref{sec:bg-cp}) by partitioning the $N$ GPUs into $N/u$ groups of $u$ consecutive GPUs, where GPU $p$ is member $j = p \bmod u$ of group $g = \lfloor p/u \rfloor$. Whereas USP pairs Ulysses with ring attention, \fcp{} pairs it with direct peer exchanges: Uly$\times$PQ and Uly$\times$AG.

\textbf{Uly$\times$PQ} pairs Ulysses with pass-Q (Figure~\ref{fig:unified}). Group $g$ holds the KV cache of its own tokens, and its member $j$ holds head slice $H_j$, which is $1/u$ of the heads. GPU $p$ receives the queries of head slice $H_j$ from all $N$ GPUs and attends them to the K and V of group $g$. The GPU that owns a query then receives $N/u$ partial outputs, one from each group, and merges them in-kernel. With $u=1$ this reduces to pass-Q, and with $u=N$ each GPU holds all tokens of $1/N$ of the heads as in Ulysses. With a causal mask, key $t$ goes to group $t \bmod (N/u)$, and queries within each group use the zigzag split of \S\ref{sec:bg-cp}.

Compared with pass-Q, each GPU receives the queries of $H/u$ heads and $N/u$ partial outputs instead of $N$. In exchange, any new K/V rows added to the cache must reach the $u$ GPUs of their group. The kernel sends these rows alongside Q and appends them to the head-split cache in the same symmetric buffer, avoiding a separate collective. The fastest $u$ depends on the shape (Figure~\ref{fig:unified}, right).

\textbf{Uly$\times$AG} pairs Ulysses with K/V all-gather. Member $j$ of group $g$ receives the queries of head slice $H_j$ from the $u$ GPUs of its group and the K and V of $H_j$ from all $N$ GPUs. It computes the output of its group's tokens for $H_j$ and stores each tile to the owning GPU, so no partial outputs need merging. With $u=1$ this reduces to K/V all-gather, and with $u=N$ to Ulysses. Unlike Ulysses, it requires at least $u$ heads rather than $N$.

\subsection{Deadlock freedom and buffer reuse}
\label{sec:protocol}

Because all four fused variants spin-wait inside one kernel and reuse symmetric buffers across calls (\S\ref{sec:ulysses}--\S\ref{sec:unified}), correctness relies on two invariants.

First, a wait never depends on a CTA that has not launched. FA4 normally launches at most one CTA per SM, but with a causal mask or split-KV it launches one CTA per output tile, which can exceed 148 SMs. If each block had a fixed sender, a running CTA could deadlock waiting for a sender that cannot launch while the waiting CTA occupies its SM. With the block counter of \S\ref{sec:ulysses}, only active communication warps claim blocks (including the waiting CTA's own), so every block is eventually sent.

Second, consecutive calls alternate between two copies of every buffer and counter: call $e$ uses copy $e \bmod 2$. Before a GPU can start call $e+2$, it must receive data that every peer sends during call $e+1$, which each peer issues only after finishing call $e$. Call $e+2$ can therefore reuse call $e$'s buffers without a barrier.

\subsection{Why SM stores instead of copy engines}
\label{sec:ce-design}

Copy engines transfer data between GPUs without occupying SMs, which works well for libraries such as TensorRT-LLM and fast-ulysses~\cite{fastulysses} that exchange large contiguous buffers per peer and amortize the fixed launch overhead of each copy. In contrast, \fcp{} exchanges 128-row single-head blocks (tens of kilobytes each), where that fixed launch overhead prevents per-block copy-engine transfers from saturating NVLink. Batching each peer's blocks into coarser transfers would instead stall attention until an entire transfer finishes. In addition, a running kernel cannot launch copy-engine transfers, so returning output tiles would require signaling a host stream and adding latency to every tile. SM stores avoid both limits: the communication warp pushes each block individually, receivers start attending once a peer's blocks arrive, and concurrent stores do not slow attention (Appendix~\ref{sec:ce}).

\begin{figure*}[t]
\centering
\includegraphics[width=\textwidth]{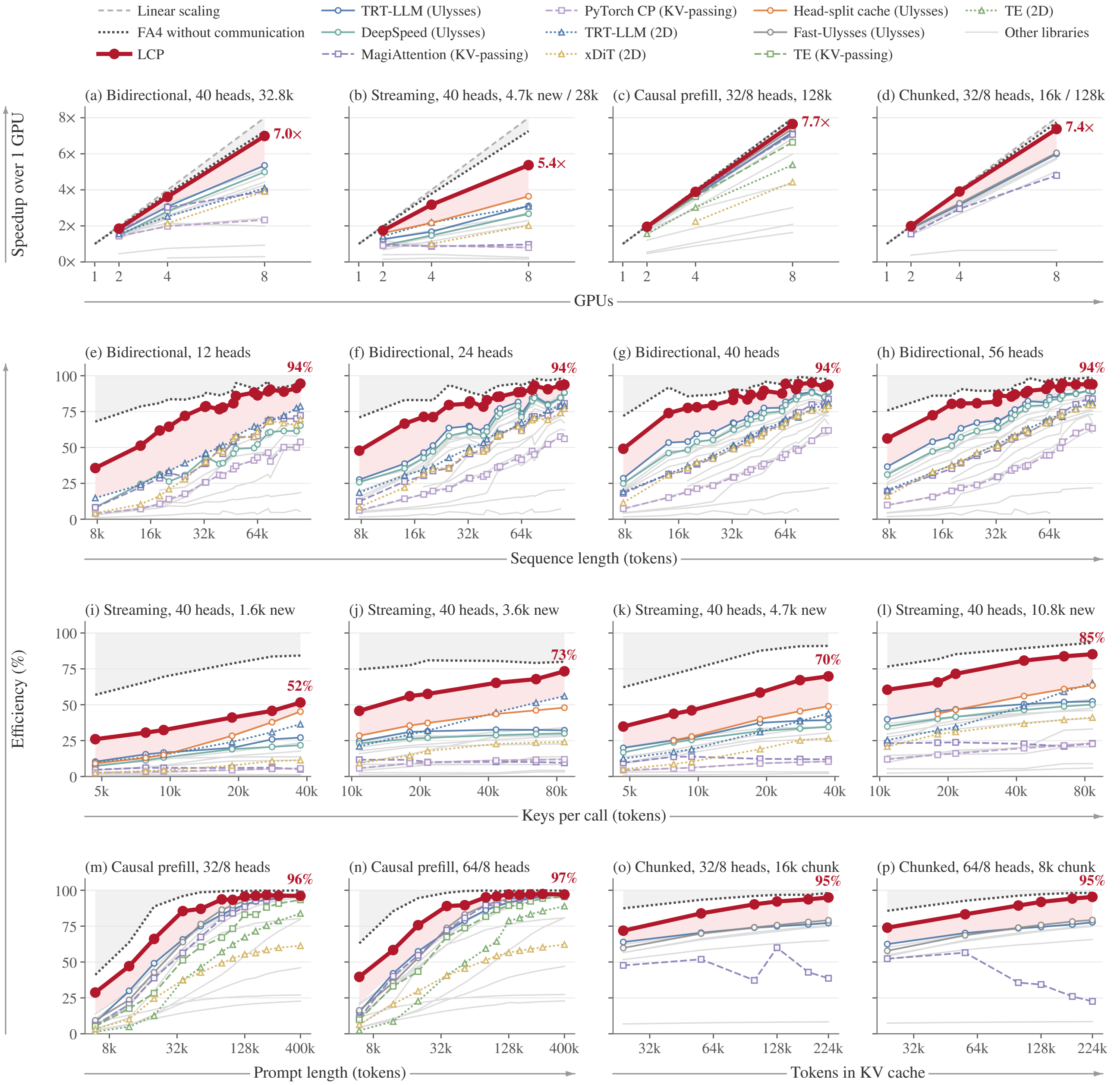}
\caption{Speedup over single-GPU FA4 (a--d) and 8-GPU parallel efficiency (e--p) across bidirectional, streaming, causal prefill, and chunked prefill attention (head dimension 128; ``32/8 heads'' denotes 32 query and 8 K/V heads). Each panel plots our fastest \fcp{} variant against 13 baseline libraries and a compute-only FA4 upper bound without communication (dotted line). See Appendix~\ref{sec:more-kernel} for more shapes and GPU counts.}
\label{fig:eff}
\end{figure*}

\begin{figure*}[t]
    \centering
    \includegraphics[width=\textwidth]{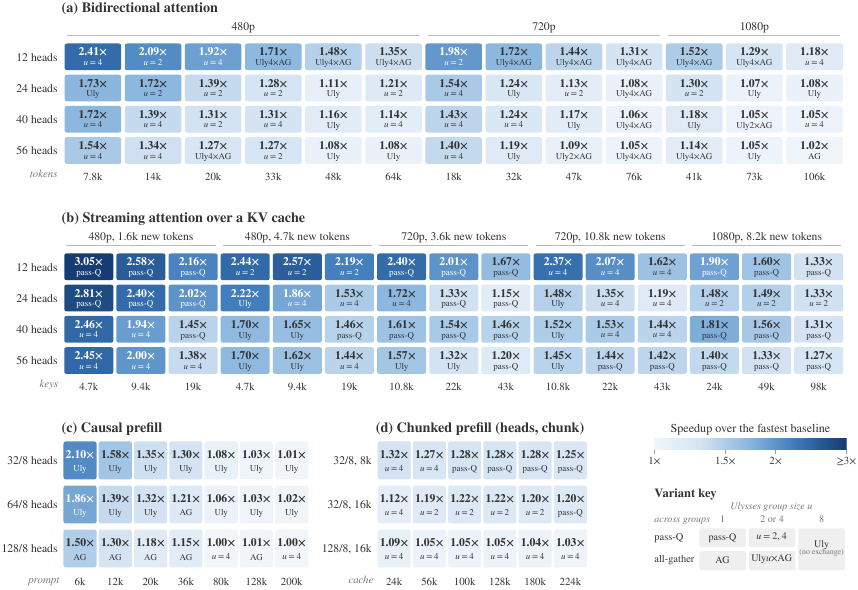}
    \caption{Speedup of \fcp{} over the fastest baseline at 8 GPUs, with head dimension 128. Each cell gives the speedup and the fastest \fcp{} variant. Uly is Ulysses and AG is K/V all-gather. $u{=}2$ and $u{=}4$ are Uly$\times$PQ with group size $u$. Uly$u$$\times$AG is Uly$\times$AG with group size $u$ (\S\ref{sec:unified}). In (c) and (d), ``32/8'' means 32 query heads and 8 K/V heads. The second number in (d) is the chunk size.}
    \label{fig:modemap}
\end{figure*}

\section{Evaluation}
\label{sec:eval}

Figures~\ref{fig:eff} and~\ref{fig:modemap} compare \fcp{} with the fastest baseline on each shape. Across all shapes, \fcp{} achieves a geometric-mean speedup of $1.12\times$ at 2 GPUs, $1.23\times$ at 4 and $1.39\times$ at 8. The largest gains appear when communication makes up a large share of the call compared to attention computation. On bidirectional attention, \fcp{} reaches 88\% median parallel efficiency at 8 GPUs. The best algorithm is shape dependent: pass-Q and Uly$\times$PQ are fastest on most streaming shapes, Uly$\times$PQ on most chunked shapes, and fused Ulysses on most causal prefill shapes.

\subsection{Setup}
\label{sec:eval-setup}

\textbf{Hardware and software.} All experiments run on one node with 8 B200 GPUs (180\,GB each, 1000\,W power limit) connected via NVLink 5 and NVSwitch, using NVIDIA driver 580.105.08, CUDA 13.0, PyTorch 2.12.1, FA4 4.0.0b32, and CuTe DSL 4.7. We fixed a CUDA 13 slowdown in FA4 at head dimension 64 (Appendix~\ref{sec:fa4-cu13}) and use this fixed version for \fcp{} and all FA4-based baselines.

\textbf{Clocks.} We lock every GPU's SM clock to 1350\,MHz for reproducible measurements. Relative speedups remain consistent at default unlocked clocks.

\textbf{Timing.} Each method runs one process per GPU, with one-time setup (buffer allocation and \fcp{} tuning) excluded from timing. After 10 warm-up calls, we time 50 calls with CUDA events on each GPU, clearing the L2 cache, refilling inputs with random values, and synchronizing GPUs before each call. We take the slowest GPU's latency on each call and report the median across calls. Required input reorderings, such as zigzag, are not timed.

\textbf{Shapes.} We cover four kinds of long-context attention: bidirectional attention over a full sequence, streaming attention of a new block over a KV cache, causal prefill, and chunked prefill over a KV cache. Bidirectional and streaming shapes come from video generation and use 12 to 56 heads with multi-head attention (MHA) at 480p (1{,}560 tokens per latent frame), 720p (3{,}600) and 1080p (8{,}160). Bidirectional calls have 7.8k--112k tokens and head dimension 64 or 128. Streaming calls attend a block of 1 or 3 frames (1.6k--10.8k tokens) to 4.7k--98k keys, the cache and the block together. LLM causal prefill uses 4 to 128 query heads with 1 to 16 K/V heads, head dimension 64 or 128 and 6k--410k tokens. Chunked prefill attends a chunk of 2k--16k tokens to 27k--246k keys, with 32 to 128 query heads and 4 to 16 K/V heads. These lengths are typical of production use. In a trace of 761 million GitHub Copilot calls, the median prompt is 68k tokens, 63k of them read from a KV cache~\cite{liu2026copilot}.

\textbf{Baselines.} We compare against 13 libraries: DeepSpeed-Ulysses~\cite{jacobs2023deepspeed}, VeOmni~\cite{veomni}, fast-ulysses~\cite{fastulysses}, xDiT~\cite{fang2024xdit} (Ulysses, ring, USP), TensorRT-LLM~\cite{trtllm2026visualgen} (Ulysses, async Ulysses, ring, Attention2D), FlashInfer~\cite{ye2025flashinfer}, Transformer Engine~\cite{transformerengine}, PyTorch CP~\cite{pytorchcp}, ring-flash-attention~\cite{ringflashattn}, MagiAttention~\cite{magiattention2025}, ParallelKittens~\cite{sul2026parallelkittens} (Ulysses), Triton-distributed~\cite{zheng2025tritondistributed} and the JAX implementation of Ring Attention~\cite{liu2024ring}. We run every context-parallel mode and attention kernel each library offers (including FA4 and cuDNN) and compare against the fastest configuration on each shape. Every library receives the new block and KV cache split by sequence across GPUs. For streaming, we also include Ulysses with a head-split KV cache, which exchanges only the new block via fast-ulysses or NCCL and appends the new K and V to the cache within the timed call (as \fcp{}'s pass-Q and Uly$\times$PQ do). Before timing, we verify every configuration for numerical correctness against single-GPU attention across 2, 4, and 8 GPUs. ParallelKittens requires head dimension 128 and a multiple of 16 heads per GPU, so Appendix~\ref{sec:pk} evaluates it on wider shapes.

\textbf{Speedup and efficiency.} $T_1$ is the latency of FA4 on one GPU over the full sequence. On $N$ GPUs, we report speedup $T_1/T_N$ and parallel efficiency $T_1/(N\,T_N)$. Even with zero communication, efficiency stays below 1 because each GPU processes a smaller shard. To measure this compute-only bound, we run FA4 on a single GPU over a $1/N$ shard partitioned by sequence (zigzag for causal), by heads, or by keys (excluding the partial-output merge), and report the fastest of the three.

\textbf{Numerics.} \fcp{} computes the same FA4 attention tiles as single-GPU FA4, differing only in the summation order across K/V blocks and splits. All \fcp{} variants pass our numerical correctness checks.

\subsection{End-to-end}
\label{sec:eval-e2e}

We integrated \fcp{} into diffusers~\cite{diffusers}, vLLM-Omni~\cite{vllmomni}, SGLang~\cite{zheng2024sglang}, and the official FastFrames runtime~\cite{chou2026fastframes}, comparing against each framework's fastest native context-parallel implementation. Figure~\ref{fig:e2e} reports transformer forward-pass latency reductions across Wan, LTX-2~\cite{ltx2}, Cosmos3-Nano~\cite{cosmos3}, LingBot-World, FastFrames-S/L, Qwen-Image, FLUX.2-dev~\cite{flux2}, Qwen3-30B-A3B~\cite{qwen3}, and GLM-4.5-Air~\cite{glm45}. \fcp{} cuts end-to-end latency by up to 15\% on bidirectional video, \eestreammax{} on streaming video, 43\% on image diffusion, and \eellmrange{} on LLM prefill. Because \fcp{} shards the KV cache across GPUs instead of replicating it as FastFrames does, it also reduces peak per-GPU memory on FastFrames-L by 41\%. \ifdefined\isarxiv Figure~\ref{fig:e2e} locks SM clocks to 1350\,MHz; Figure~\ref{fig:e2e-unlocked} (Appendix~\ref{sec:e2e-setup}) reports unlocked-clock results.\else Appendix~\ref{sec:e2e-setup} details the setup.\fi

\begin{figure}[t]
  \centering
  \includegraphics[width=\columnwidth]{\figimg{e2e}}
  \caption{\textbf{End-to-end latency reduction.} Each cell shows $1 - T_{\fcp{}}/T_{\text{native}}$ for one transformer forward pass against each framework's fastest native context-parallel implementation (negative values indicate \fcp{} is slower). For language models, context denotes prompt length.}
  \label{fig:e2e}
\end{figure}

\section{Related work}
\label{sec:related}

\textbf{Context-parallel attention.} Ring Attention~\cite{liu2024ring} passes K and V around a ring of GPUs and overlaps each step with attention, and DeepSpeed-Ulysses~\cite{jacobs2023deepspeed} exchanges heads instead. Later work balances the causal mask, with striped and zigzag layouts~\cite{brandon2023striped,ringflashattn} or with helper GPUs that receive queries and return partial outputs~\cite{li2024distflashattn}. USP~\cite{fang2024usp} and Attention2D~\cite{elango2025attention2d} combine two exchanges over a 2D mesh of GPUs, and TensorRT-LLM ships Attention2D with FA4~\cite{trtllm2026visualgen}. For inference over a KV cache, Meta's CP chooses between passing K/V and passing Q~\cite{yang2025metacp}, and Helix~\cite{bhatia2025helix} shards the cache for decoding and exchanges partial outputs. All of these run the communication as separate collectives or kernels around attention.

\textbf{Faster Ulysses exchanges.} fast-ulysses~\cite{fastulysses} and TensorRT-LLM move the Ulysses data with copy engines over symmetric memory. VeOmni~\cite{veomni} overlaps a separate asynchronous all-to-all for each of Q, K and V with the next projection. FlashInfer 0.7.2~\cite{flashinferrepo} stores Q, K and V into peers from the QKV projection. All keep the attention kernel unchanged.

\textbf{Fused communication kernels.} ParallelKittens~\cite{sul2026parallelkittens} fuses the K/V exchange of each ring step into one kernel with dedicated communication SMs. This ring kernel runs only on H100. On B200, ParallelKittens provides Ulysses as an all-to-all kernel before and after FA4 (Appendix~\ref{sec:pk}). mKernel~\cite{mao2026mkernel} fuses ring attention across nodes. \fcp{} overlaps the exchange with attention on the same SM. Other work overlaps communication with GEMM tile by tile, for tensor and expert parallelism. TileLink~\cite{zheng2025tilelink}, FLUX~\cite{chang2024flux} and Comet~\cite{zhang2025comet} fuse the communication into the GEMM kernel. FlashOverlap~\cite{hong2026flashoverlap} signals finished tiles to separate collectives. T3~\cite{pati2024t3} adds hardware that tracks GEMM stores and triggers the reduce-scatter. These target GEMM, not attention.

\section{Limitations and future work}
\label{sec:limits}

\fcp{} currently implements only the forward pass, targeting inference; extending the same fusion to the backward pass for training is future work. We evaluate \fcp{} within a single 8-GPU node because we did not have access to a larger NVLink domain such as GB200 NVL72, though \fcp{} relies only on NVLink stores and should extend to larger domains (multi-node execution across NVLink domains remains future work). Finally, our implementation builds on FlashAttention-4's Blackwell kernel and does not transfer directly to other GPU generations.

\section{Conclusion}
We presented \fcp{}, a single-kernel design for context-parallel attention that fuses inter-GPU NVLink communication into FlashAttention-4 on Blackwell GPUs. By running block-level transfers on FA4's unused warp over symmetric memory, \fcp{} removes separate collective launches, layout copies, and kernel-boundary barriers across five CP algorithms: Ulysses, K/V all-gather, pass-Q, Uly$\times$PQ, and Uly$\times$AG. Across video generation, image diffusion, and LLM prefill, \fcp{} outperforms existing context-parallel libraries and reduces end-to-end latency in production serving frameworks.

\bibliography{refs}

\begin{thebibliography}{55}
\providecommand{\natexlab}[1]{#1}
\providecommand{\url}[1]{\texttt{#1}}
\expandafter\ifx\csname urlstyle\endcsname\relax
  \providecommand{\doi}[1]{doi: #1}\else
  \providecommand{\doi}{doi: \begingroup \urlstyle{rm}\Url}\fi

\bibitem[Bhatia et~al.(2025)Bhatia, More, Borkar, Mitra, Matas, Zhao, Golub,
  Mudigere, Pharris, and Rouhani]{bhatia2025helix}
Bhatia, N., More, A., Borkar, R., Mitra, T., Matas, R., Zhao, R., Golub, M.,
  Mudigere, D., Pharris, B., and Rouhani, B.~D.
\newblock {Helix Parallelism: Rethinking Sharding Strategies for Interactive
  Multi-Million-Token LLM Decoding}.
\newblock \emph{arXiv preprint arXiv:2507.07120}, 2025.
\newblock URL \url{https://arxiv.org/abs/2507.07120}.

\bibitem[{Black Forest Labs}(2025)]{flux2}
{Black Forest Labs}.
\newblock {FLUX.2: Frontier Visual Intelligence}.
\newblock \url{https://bfl.ai/blog/flux-2}, 2025.

\bibitem[Brandon et~al.(2023)Brandon, Nrusimha, Qian, Ankner, Jin, Song, and
  Ragan-Kelley]{brandon2023striped}
Brandon, W., Nrusimha, A., Qian, K., Ankner, Z., Jin, T., Song, Z., and
  Ragan-Kelley, J.
\newblock {Striped Attention: Faster Ring Attention for Causal Transformers}.
\newblock \emph{arXiv preprint arXiv:2311.09431}, 2023.
\newblock URL \url{https://arxiv.org/abs/2311.09431}.

\bibitem[{ByteDance Seed}(2026)]{veomni}
{ByteDance Seed}.
\newblock {VeOmni}.
\newblock \url{https://github.com/ByteDance-Seed/VeOmni}, 2026.

\bibitem[Chang et~al.(2024)Chang, Bao, Hou, Jiang, Zheng, Zhong, Zhang, Song,
  Yao, Jiang, Lin, Jin, and Liu]{chang2024flux}
Chang, L.-W., Bao, W., Hou, Q., Jiang, C., Zheng, N., Zhong, Y., Zhang, X.,
  Song, Z., Yao, C., Jiang, Z., Lin, H., Jin, X., and Liu, X.
\newblock {FLUX: Fast Software-based Communication Overlap On GPUs Through
  Kernel Fusion}.
\newblock \emph{arXiv preprint arXiv:2406.06858}, 2024.
\newblock URL \url{https://arxiv.org/abs/2406.06858}.

\bibitem[Chou et~al.(2026)Chou, Yang, Luan, Mescheder, Dong, Richter, and
  Koltun]{chou2026fastframes}
Chou, G., Yang, G., Luan, F., Mescheder, L., Dong, W., Richter, S.~R., and
  Koltun, V.
\newblock {FastFrames: Video Generation at Interactive Latency}.
\newblock \emph{arXiv preprint arXiv:2611.23226}, 2026.
\newblock URL \url{https://arxiv.org/abs/2611.23226}.

\bibitem[Dao(2024)]{dao2024flashattention2}
Dao, T.
\newblock {FlashAttention-2: Faster Attention with Better Parallelism and Work
  Partitioning}.
\newblock In \emph{International Conference on Learning Representations
  (ICLR)}, 2024.
\newblock URL \url{https://arxiv.org/abs/2307.08691}.

\bibitem[Dao et~al.(2022)Dao, Fu, Ermon, Rudra, and
  R{\'e}]{dao2022flashattention}
Dao, T., Fu, D.~Y., Ermon, S., Rudra, A., and R{\'e}, C.
\newblock {FlashAttention: Fast and Memory-Efficient Exact Attention with
  IO-Awareness}.
\newblock In \emph{Advances in Neural Information Processing Systems}, 2022.

\bibitem[Dao et~al.(2023)Dao, Haziza, Massa, and Sizov]{dao2023flashdecoding}
Dao, T., Haziza, D., Massa, F., and Sizov, G.
\newblock {Flash-Decoding for Long-Context Inference}.
\newblock PyTorch blog, \url{https://pytorch.org/blog/flash-decoding/}, 2023.

\bibitem[Elango(2025)]{elango2025attention2d}
Elango, V.
\newblock {ATTENTION2D: Communication Efficient Distributed Self-Attention
  Mechanism}.
\newblock \emph{arXiv preprint arXiv:2503.15758}, 2025.
\newblock URL \url{https://arxiv.org/abs/2503.15758}.

\bibitem[Fang \& Zhao(2024)Fang and Zhao]{fang2024usp}
Fang, J. and Zhao, S.
\newblock {USP: A Unified Sequence Parallelism Approach for Long Context
  Generative AI}.
\newblock \emph{arXiv preprint arXiv:2405.07719}, 2024.
\newblock URL \url{https://arxiv.org/abs/2405.07719}.

\bibitem[Fang et~al.(2024)Fang, Pan, Sun, Li, and Wang]{fang2024xdit}
Fang, J., Pan, J., Sun, X., Li, A., and Wang, J.
\newblock {xDiT: an Inference Engine for Diffusion Transformers (DiTs) with
  Massive Parallelism}.
\newblock \emph{arXiv preprint arXiv:2411.01738}, 2024.
\newblock URL \url{https://arxiv.org/abs/2411.01738}.

\bibitem[{fast-ulysses Authors}(2026)]{fastulysses}
{fast-ulysses Authors}.
\newblock {fast-ulysses}.
\newblock \url{https://github.com/triple-mu/fast-ulysses}, 2026.

\bibitem[{FlashInfer Contributors}(2026)]{flashinferrepo}
{FlashInfer Contributors}.
\newblock {FlashInfer 0.7.2}.
\newblock \url{https://github.com/flashinfer-ai/flashinfer}, 2026.
\newblock
  \texttt{flashinfer/comm/}\allowbreak\texttt{cake\_qkv\_norm\_rope\_exchange\_overlap.py}.

\bibitem[{Gemini Team}(2024)]{gemini2024}
{Gemini Team}.
\newblock {Gemini 1.5: Unlocking Multimodal Understanding across Millions of
  Tokens of Context}.
\newblock \emph{arXiv preprint arXiv:2403.05530}, 2024.

\bibitem[{GLM-4.5 Team}(2025)]{glm45}
{GLM-4.5 Team}.
\newblock {GLM-4.5: Agentic, Reasoning, and Coding (ARC) Foundation Models}.
\newblock \emph{arXiv preprint arXiv:2508.06471}, 2025.
\newblock URL \url{https://arxiv.org/abs/2508.06471}.

\bibitem[HaCohen et~al.(2026)]{ltx2}
HaCohen, Y. et~al.
\newblock {LTX-2: Efficient Joint Audio-Visual Foundation Model}.
\newblock \emph{arXiv preprint arXiv:2601.03233}, 2026.
\newblock URL \url{https://arxiv.org/abs/2601.03233}.

\bibitem[He et~al.(2025)He, Peng, Liu, Wang, Zhang, Cui, Kang, Jiang, An, Ren,
  Xu, Guo, Gong, Wu, Li, Song, Liu, Li, and Zhou]{he2025matrixgame2}
He, X., Peng, C., Liu, Z., Wang, B., Zhang, Y., Cui, Q., Kang, F., Jiang, B.,
  An, M., Ren, Y., Xu, B., Guo, H.-X., Gong, K., Wu, S., Li, W., Song, X., Liu,
  Y., Li, Y., and Zhou, Y.
\newblock {Matrix-Game 2.0: An Open-Source, Real-Time, and Streaming
  Interactive World Model}.
\newblock \emph{arXiv preprint arXiv:2508.13009}, 2025.
\newblock URL \url{https://arxiv.org/abs/2508.13009}.

\bibitem[Hong et~al.(2026)Hong, Li, Liu, Mao, Wu, Huang, Chen, Wang, Zhang,
  Zhu, Dai, and Wang]{hong2026flashoverlap}
Hong, K., Li, X., Liu, M., Mao, Q., Wu, T., Huang, Z., Chen, L., Wang, Z.,
  Zhang, Y., Zhu, Z., Dai, G., and Wang, Y.
\newblock {Efficient and Adaptable Overlapping for Computation and
  Communication via Signaling and Reordering}.
\newblock In \emph{European Conference on Computer Systems (EuroSys)}, 2026.
\newblock URL \url{https://arxiv.org/abs/2504.19519}.

\bibitem[Huang et~al.(2025)Huang, Li, He, Zhou, and
  Shechtman]{huang2025selfforcing}
Huang, X., Li, Z., He, G., Zhou, M., and Shechtman, E.
\newblock {Self Forcing: Bridging the Train-Test Gap in Autoregressive Video
  Diffusion}.
\newblock In \emph{Advances in Neural Information Processing Systems
  (NeurIPS)}, 2025.
\newblock URL \url{https://arxiv.org/abs/2506.08009}.

\bibitem[Jacobs et~al.(2023)Jacobs, Tanaka, Zhang, Zhang, Song, Rajbhandari,
  and He]{jacobs2023deepspeed}
Jacobs, S.~A., Tanaka, M., Zhang, C., Zhang, M., Song, S.~L., Rajbhandari, S.,
  and He, Y.
\newblock {DeepSpeed Ulysses: System Optimizations for Enabling Training of
  Extreme Long Sequence Transformer Models}.
\newblock \emph{arXiv preprint arXiv:2309.14509}, 2023.
\newblock URL \url{https://arxiv.org/abs/2309.14509}.

\bibitem[Li et~al.(2024)Li, Shao, Xie, Xing, Ma, Stoica, Gonzalez, and
  Zhang]{li2024distflashattn}
Li, D., Shao, R., Xie, A., Xing, E.~P., Ma, X., Stoica, I., Gonzalez, J.~E.,
  and Zhang, H.
\newblock {DISTFLASHATTN: Distributed Memory-efficient Attention for
  Long-context LLMs Training}.
\newblock In \emph{Conference on Language Modeling (COLM)}, 2024.
\newblock URL \url{https://arxiv.org/abs/2310.03294}.

\bibitem[Li et~al.(2023)Li, Xue, Baranwal, Li, and You]{li2023sequence}
Li, S., Xue, F., Baranwal, C., Li, Y., and You, Y.
\newblock {Sequence Parallelism: Long Sequence Training from System
  Perspective}.
\newblock In \emph{Proceedings of the 61st Annual Meeting of the Association
  for Computational Linguistics (ACL)}, 2023.
\newblock URL \url{https://arxiv.org/abs/2105.13120}.

\bibitem[Liu et~al.(2026)Liu, Qiu, Goiri, Fonseca, Bianchini, and
  Choukse]{liu2026copilot}
Liu, B., Qiu, H., Goiri, {\'I}., Fonseca, R., Bianchini, R., and Choukse, E.
\newblock {Agentic Coding in the Wild: Characterizing GitHub Copilot at
  Production Scale}.
\newblock \emph{arXiv preprint arXiv:2608.00101}, 2026.

\bibitem[Liu et~al.(2024)Liu, Zaharia, and Abbeel]{liu2024ring}
Liu, H., Zaharia, M., and Abbeel, P.
\newblock {Ring Attention with Blockwise Transformers for Near-Infinite
  Context}.
\newblock In \emph{International Conference on Learning Representations
  (ICLR)}, 2024.
\newblock URL \url{https://arxiv.org/abs/2310.01889}.

\bibitem[{Llama Team, AI @ Meta}(2024)]{grattafiori2024llama3}
{Llama Team, AI @ Meta}.
\newblock {The Llama 3 Herd of Models}.
\newblock \emph{arXiv preprint arXiv:2407.21783}, 2024.
\newblock URL \url{https://arxiv.org/abs/2407.21783}.

\bibitem[Mao et~al.(2026)Mao, Zhang, Chew, Ma, Raiciu, Zhou, Shenker, and
  Stoica]{mao2026mkernel}
Mao, Z., Zhang, Y., Chew, S.~W., Ma, S., Raiciu, C., Zhou, Y., Shenker, S., and
  Stoica, I.
\newblock {mKernel: Fast Multi-GPU, Multi-Node Fused Kernels}.
\newblock \emph{arXiv preprint arXiv:2609.13585}, 2026.
\newblock URL \url{https://arxiv.org/abs/2609.13585}.

\bibitem[Milakov \& Gimelshein(2018)Milakov and Gimelshein]{milakov2018online}
Milakov, M. and Gimelshein, N.
\newblock {Online normalizer calculation for softmax}.
\newblock \emph{arXiv preprint arXiv:1805.02867}, 2018.

\bibitem[{NVIDIA}(2026{\natexlab{a}})]{cosmos3}
{NVIDIA}.
\newblock {Cosmos 3: Omnimodal World Models for Physical AI}.
\newblock \emph{arXiv preprint arXiv:2606.02800}, 2026{\natexlab{a}}.
\newblock URL \url{https://arxiv.org/abs/2606.02800}.

\bibitem[{NVIDIA}(2026{\natexlab{b}})]{megatroncp}
{NVIDIA}.
\newblock {Context Parallelism Overview ({Megatron Core} Developer Guide)}.
\newblock
  \url{https://docs.nvidia.com/megatron-core/developer-guide/latest/user-guide/features/context_parallel.html},
  2026{\natexlab{b}}.

\bibitem[{NVIDIA}(2026{\natexlab{c}})]{nvidiaptx}
{NVIDIA}.
\newblock {Parallel Thread Execution ISA}.
\newblock \url{https://docs.nvidia.com/cuda/parallel-thread-execution/},
  2026{\natexlab{c}}.

\bibitem[{NVIDIA}(2026{\natexlab{d}})]{transformerengine}
{NVIDIA}.
\newblock {Transformer Engine}.
\newblock \url{https://github.com/NVIDIA/TransformerEngine},
  2026{\natexlab{d}}.

\bibitem[{NVIDIA TensorRT LLM Team}(2026)]{trtllm2026visualgen}
{NVIDIA TensorRT LLM Team}.
\newblock {Scaling Video Generation Across {NVL72} Rack with {TensorRT-LLM}}.
\newblock
  \url{https://nvidia.github.io/TensorRT-LLM/latest/blogs/tech_blog/blog25_Scaling_Video_Generation_Across_NVL72_Rack_with_TensorRT-LLM.html},
  2026.

\bibitem[Pati et~al.(2024)Pati, Aga, Islam, Jayasena, and Sinclair]{pati2024t3}
Pati, S., Aga, S., Islam, M., Jayasena, N., and Sinclair, M.~D.
\newblock {T3: Transparent Tracking \& Triggering for Fine-grained Overlap of
  Compute \& Collectives}.
\newblock In \emph{ACM International Conference on Architectural Support for
  Programming Languages and Operating Systems (ASPLOS)}, 2024.
\newblock URL \url{https://arxiv.org/abs/2401.16677}.

\bibitem[{PyTorch Team}(2026)]{pytorchcp}
{PyTorch Team}.
\newblock {Introduction to Context Parallel}.
\newblock
  \url{https://docs.pytorch.org/tutorials/unstable/context_parallel.html},
  2026.

\bibitem[{Qwen Team}(2025)]{qwen3}
{Qwen Team}.
\newblock {Qwen3 Technical Report}.
\newblock \emph{arXiv preprint arXiv:2505.09388}, 2025.
\newblock URL \url{https://arxiv.org/abs/2505.09388}.

\bibitem[{Robbyant Team}(2026)]{lingbot2026}
{Robbyant Team}.
\newblock {Advancing Open-source World Models}.
\newblock \emph{arXiv preprint arXiv:2601.20540}, 2026.

\bibitem[{Sand AI}(2025)]{magi1}
{Sand AI}.
\newblock {MAGI-1: Autoregressive Video Generation at Scale}.
\newblock \emph{arXiv preprint arXiv:2505.13211}, 2025.
\newblock URL \url{https://arxiv.org/abs/2505.13211}.

\bibitem[Shah et~al.(2024)Shah, Bikshandi, Zhang, Thakkar, Ramani, and
  Dao]{shah2024flashattention3}
Shah, J., Bikshandi, G., Zhang, Y., Thakkar, V., Ramani, P., and Dao, T.
\newblock {FlashAttention-3: Fast and Accurate Attention with Asynchrony and
  Low-precision}.
\newblock In \emph{Advances in Neural Information Processing Systems
  (NeurIPS)}, 2024.
\newblock URL \url{https://arxiv.org/abs/2407.08608}.

\bibitem[Sul et~al.(2026)Sul, Arora, Spector, and
  R{\'e}]{sul2026parallelkittens}
Sul, S.~H., Arora, S., Spector, B.~F., and R{\'e}, C.
\newblock {ParallelKittens: Systematic and Practical Simplification of
  Multi-GPU AI Kernels}.
\newblock In \emph{Proceedings of Machine Learning and Systems (MLSys)}, 2026.
\newblock URL \url{https://arxiv.org/abs/2511.13940}.

\bibitem[Tao \& Huang(2025)Tao and Huang]{magiattention2025}
Tao, Z. and Huang, Y.
\newblock {MagiAttention: A Distributed Attention Towards Linear Scalability
  for Ultra-Long Context, Heterogeneous Mask Training}.
\newblock \url{https://github.com/SandAI-org/MagiAttention}, 2025.

\bibitem[{The Movie Gen team @ Meta}(2024)]{polyak2024moviegen}
{The Movie Gen team @ Meta}.
\newblock {Movie Gen: A Cast of Media Foundation Models}.
\newblock \emph{arXiv preprint arXiv:2410.13720}, 2024.
\newblock URL \url{https://arxiv.org/abs/2410.13720}.

\bibitem[{vLLM-Omni Team}(2026)]{vllmomni}
{vLLM-Omni Team}.
\newblock {vLLM-Omni Technical Report: A Unified Serving Runtime for
  Omni-Modality Generation}.
\newblock \emph{arXiv preprint arXiv:2610.09307}, 2026.
\newblock URL \url{https://arxiv.org/abs/2610.09307}.

\bibitem[{vLLM Team}(2026)]{vllmcp}
{vLLM Team}.
\newblock {Context Parallel Deployment}.
\newblock
  \url{https://docs.vllm.ai/en/stable/serving/context_parallel_deployment/},
  2026.

\bibitem[von Platen et~al.(2022)von Platen, Patil, Lozhkov, Cuenca, Lambert,
  Rasul, Davaadorj, Nair, Paul, Berman, Xu, Liu, and Wolf]{diffusers}
von Platen, P., Patil, S., Lozhkov, A., Cuenca, P., Lambert, N., Rasul, K.,
  Davaadorj, M., Nair, D., Paul, S., Berman, W., Xu, Y., Liu, S., and Wolf, T.
\newblock {Diffusers: State-of-the-art diffusion models}.
\newblock \url{https://github.com/huggingface/diffusers}, 2022.

\bibitem[{Wan Team, Alibaba Group}(2025)]{wan2025}
{Wan Team, Alibaba Group}.
\newblock {Wan: Open and Advanced Large-Scale Video Generative Models}.
\newblock \emph{arXiv preprint arXiv:2503.20314}, 2025.
\newblock URL \url{https://arxiv.org/abs/2503.20314}.

\bibitem[Wu et~al.(2025)]{wu2025qwenimage}
Wu, C. et~al.
\newblock {Qwen-Image Technical Report}.
\newblock \emph{arXiv preprint arXiv:2508.02324}, 2025.

\bibitem[Yang et~al.(2025)Yang, Yang, Ibrahim, Xie, Tang, Sizov, Reizenstein,
  Park, and Huang]{yang2025metacp}
Yang, A., Yang, J., Ibrahim, A., Xie, X., Tang, B., Sizov, G., Reizenstein, J.,
  Park, J., and Huang, J.
\newblock {Context Parallelism for Scalable Million-Token Inference}.
\newblock In \emph{Proceedings of Machine Learning and Systems (MLSys)}, 2025.
\newblock URL \url{https://arxiv.org/abs/2411.01783}.

\bibitem[Ye et~al.(2025)Ye, Chen, Lai, Lin, Zhang, Wang, Chen, Kasikci, Grover,
  Krishnamurthy, and Ceze]{ye2025flashinfer}
Ye, Z., Chen, L., Lai, R., Lin, W., Zhang, Y., Wang, S., Chen, T., Kasikci, B.,
  Grover, V., Krishnamurthy, A., and Ceze, L.
\newblock {FlashInfer: Efficient and Customizable Attention Engine for LLM
  Inference Serving}.
\newblock In \emph{Proceedings of Machine Learning and Systems (MLSys)}, 2025.
\newblock URL \url{https://arxiv.org/abs/2501.01005}.

\bibitem[Zadouri et~al.(2026)Zadouri, Hoehnerbach, Shah, Liu, Thakkar, and
  Dao]{zadouri2026flashattention4}
Zadouri, T., Hoehnerbach, M., Shah, J., Liu, T., Thakkar, V., and Dao, T.
\newblock {FlashAttention-4: Algorithm and Kernel Pipelining Co-Design for
  Asymmetric Hardware Scaling}.
\newblock \emph{arXiv preprint arXiv:2603.05451}, 2026.

\bibitem[Zhang et~al.(2025)Zhang, Zheng, Lin, Jiang, Bao, Jiang, Hou, Cui,
  Zheng, Chang, Chen, and Liu]{zhang2025comet}
Zhang, S., Zheng, N., Lin, H., Jiang, Z., Bao, W., Jiang, C., Hou, Q., Cui, W.,
  Zheng, S., Chang, L.-W., Chen, Q., and Liu, X.
\newblock {Comet: Fine-grained Computation-communication Overlapping for
  Mixture-of-Experts}.
\newblock In \emph{Proceedings of Machine Learning and Systems (MLSys)}, 2025.
\newblock URL \url{https://arxiv.org/abs/2502.19811}.

\bibitem[Zheng et~al.(2024)Zheng, Yin, Xie, Sun, Huang, Yu, Cao, Kozyrakis,
  Stoica, Gonzalez, Barrett, and Sheng]{zheng2024sglang}
Zheng, L., Yin, L., Xie, Z., Sun, C., Huang, J., Yu, C.~H., Cao, S., Kozyrakis,
  C., Stoica, I., Gonzalez, J.~E., Barrett, C., and Sheng, Y.
\newblock {{SGLang}: Efficient Execution of Structured Language Model
  Programs}.
\newblock In \emph{Advances in Neural Information Processing Systems
  (NeurIPS)}, 2024.

\bibitem[Zheng et~al.(2025{\natexlab{a}})Zheng, Bao, Hou, Zheng, Fang, Huang,
  Li, Duanmu, Chen, Xu, Guo, Zheng, Jiang, Di, Wang, Ye, Lin, Chang, Lu, Liang,
  Zhai, and Liu]{zheng2025tritondistributed}
Zheng, S., Bao, W., Hou, Q., Zheng, X., Fang, J., Huang, C., Li, T., Duanmu,
  H., Chen, R., Xu, R., Guo, Y., Zheng, N., Jiang, Z., Di, X., Wang, D., Ye,
  J., Lin, H., Chang, L.-W., Lu, L., Liang, Y., Zhai, J., and Liu, X.
\newblock {Triton-distributed: Programming Overlapping Kernels on Distributed
  AI Systems with the Triton Compiler}.
\newblock \emph{arXiv preprint arXiv:2504.19442}, 2025{\natexlab{a}}.
\newblock URL \url{https://arxiv.org/abs/2504.19442}.

\bibitem[Zheng et~al.(2025{\natexlab{b}})Zheng, Fang, Zheng, Hou, Bao, Zheng,
  Jiang, Wang, Ye, Lin, Chang, and Liu]{zheng2025tilelink}
Zheng, S., Fang, J., Zheng, X., Hou, Q., Bao, W., Zheng, N., Jiang, Z., Wang,
  D., Ye, J., Lin, H., Chang, L.-W., and Liu, X.
\newblock {TileLink: Generating Efficient Compute-Communication Overlapping
  Kernels using Tile-Centric Primitives}.
\newblock In \emph{Proceedings of Machine Learning and Systems (MLSys)},
  2025{\natexlab{b}}.
\newblock URL \url{https://arxiv.org/abs/2503.20313}.

\bibitem[Zhu(2025)]{ringflashattn}
Zhu, Z.
\newblock {ring-flash-attention}.
\newblock \url{https://github.com/zhuzilin/ring-flash-attention}, 2025.

\end{thebibliography}
\bibliographystyle{mlsys2025}

\clearpage
\appendix
\setcounter{figure}{0}
\setcounter{table}{0}
\setcounter{algorithm}{0}
\renewcommand{\thefigure}{A\arabic{figure}}
\renewcommand{\thetable}{A\arabic{table}}
\renewcommand{\thealgorithm}{A\arabic{algorithm}}
\renewcommand{\theHfigure}{A\arabic{figure}}
\renewcommand{\theHtable}{A\arabic{table}}
\renewcommand{\theHalgorithm}{A\arabic{algorithm}}

\section{End-to-end setup}
\label{sec:e2e-setup}

The baseline in each framework is the fastest of the context-parallel strategies it ships (Ulysses, ring, USP, K/V all-gather or zigzag), with FA4 as the attention kernel and \texttt{torch.compile} enabled where applicable. On SGLang, both the baseline and \fcp{} use the faster of SGLang's bundled FA4 build and upstream FA4. In vLLM-Omni, we remove a per-layer CPU synchronization in LingBot-World's attention layer for both the baseline and \fcp{}. FastFrames' official runtime replicates the full KV cache on every GPU, runs \texttt{symm\_mem} all-gather plus split-KV cuDNN attention, and captures the full forward pass in a CUDA graph. We replace only self-attention with \fcp{} using a sharded KV cache (cutting per-GPU KV memory by up to $8\times$) and capture the full forward pass in a CUDA graph.

\textbf{Software.} We use vLLM-Omni 0.30.0 with vLLM 0.30.0 and PyTorch 2.13.0, SGLang 0.5.22 with PyTorch 2.14.1, and diffusers 0.41.0 and FastFrames with PyTorch 2.12.1. All use CUDA 13.0, CuTe DSL 4.7.0 and driver 580.105.08.

\textbf{Inputs.} Wan 2.1 14B generates 81 frames at 720p. LTX-2 generates 121 frames at 1088$\times$1920, Cosmos3-Nano 189 frames at 720p and LingBot-World 165 frames at 480$\times$832. FastFrames-S (1.3B, 12 heads) and FastFrames-L (14B, 40 heads) generate one latent frame at 480p (1{,}560 tokens) or 720p (3{,}600 tokens) attending to a 21-frame KV cache (32{,}760 or 75{,}600 tokens). Qwen-Image generates 928$\times$1664 images and FLUX.2-dev 1024$\times$1024 images. The language models prefill prompts of 32k, 64k and 128k tokens. We use the FP8 checkpoint of GLM-4.5-Air and YaRN rope scaling for Qwen3-30B-A3B.

\ifdefined\isarxiv
\textbf{Unlocked-clock end-to-end results.} Figure~\ref{fig:e2e} locks GPU SM clocks to 1350\,MHz for controlled comparison. Figure~\ref{fig:e2e-unlocked} repeats the end-to-end benchmarks at default (unlocked) clocks, where diffusion models run at 1965\,MHz and long-context LLM prefill throttles to 1500--1777\,MHz under the 1000\,W power cap.
\begin{figure}[t]
  \centering
  \includegraphics[width=\columnwidth]{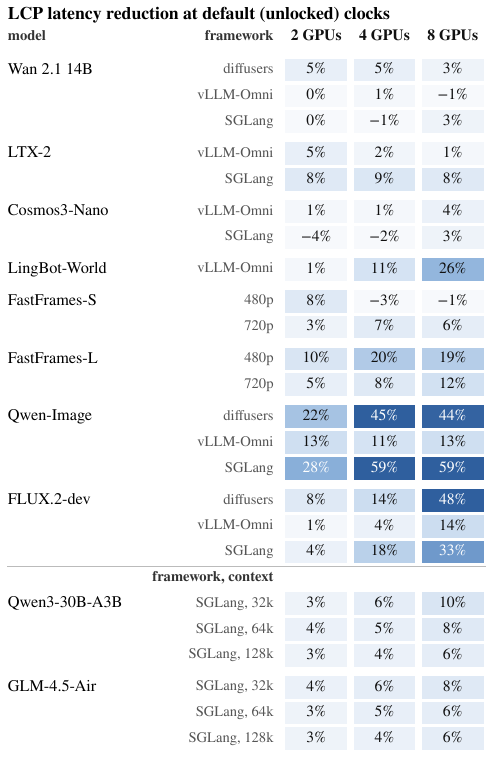}
  \caption{\textbf{End-to-end latency reduction at default (unlocked) clocks.} Same benchmarks as Figure~\ref{fig:e2e}, without SM clock locking.}
  \label{fig:e2e-unlocked}
\end{figure}
\fi

\section{Additional traces}
\label{sec:traces}

\begin{figure*}[t]
\centering
\includegraphics[width=\textwidth]{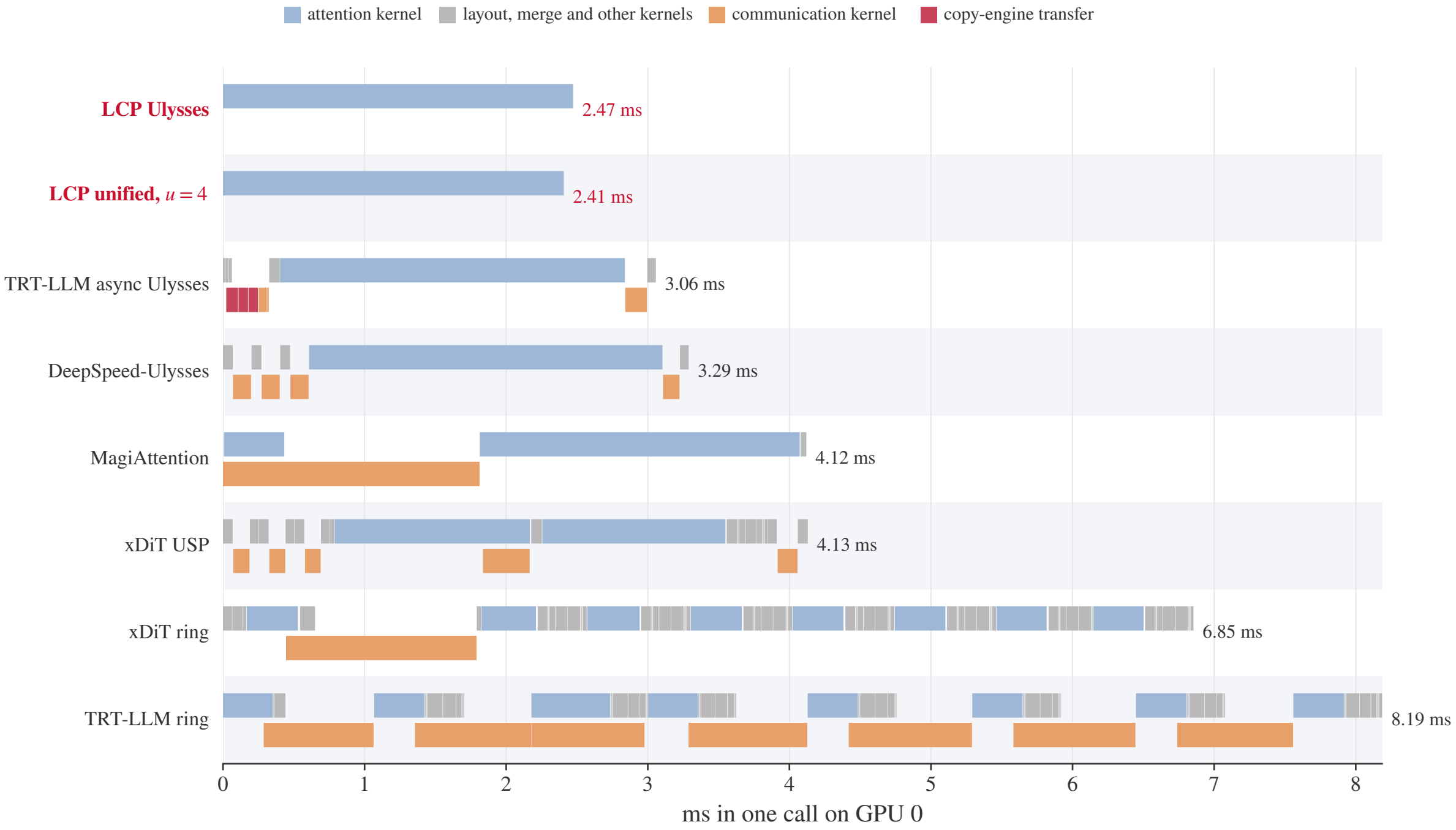}
\caption{Execution timeline on GPU 0 (from Nsight Systems traces) for one bidirectional attention call across \fcp{} and baseline libraries.}
\label{fig:libs}
\end{figure*}

Figure~\ref{fig:libs} traces each library on the bidirectional call of Figure~\ref{fig:fa4} with Nsight Systems. In TensorRT-LLM's asynchronous Ulysses and DeepSpeed-Ulysses, layout copies and communication wrap the FA4 kernel before and after attention. MagiAttention, xDiT, and TensorRT-LLM ring split attention into multiple kernels and stall for communication between steps. Both \fcp{} Ulysses and Uly$\times$PQ run attention, communication, and output merging in a single fused kernel.

\begin{figure*}[t]
\centering
\includegraphics[width=\textwidth]{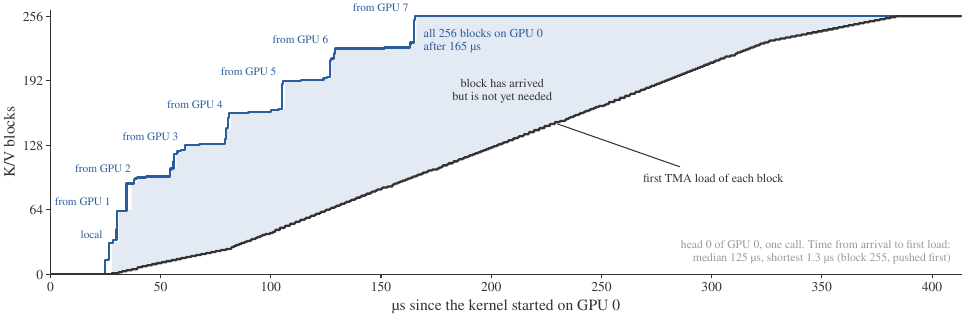}
\caption{K/V blocks of head 0 on GPU 0 in one \fcp{} Ulysses call, from an in-kernel trace of the call of Figure~\ref{fig:fa4}. The blue line counts the blocks that have arrived, first the local ones and then those of each peer. The black line counts the blocks the load warp has read at least once. Blocks arrive a median of 125\,\textmu s before their first load.}
\label{fig:arrival}
\end{figure*}

Figure~\ref{fig:arrival} shows why K/V communication adds negligible stall time in \fcp{} Ulysses: while attention starts on local blocks, the communication warps push peer blocks ahead of the load warp's demand, so remote K/V blocks are already in memory before they are needed.

\section{Additional kernel results}
\label{sec:more-kernel}

\textbf{Shapes.} Video benchmarks use 12--56 heads at head dimension 128 (plus 32 and 48 heads at head dimension 64 for bidirectional attention). Bidirectional clips span 5--41 latent frames at 480p (7.8k--64k tokens), 5--31 at 720p (18k--112k), and 5--13 at 1080p (41k--106k). Streaming benchmarks attend a 1- or 3-frame block to a 3--24 frame window (4.7k--37k keys at 480p, 10.8k--86k at 720p, and 24k--98k keys for 1-frame blocks at 1080p). LLM benchmarks use 32--128 query heads with 4--16 K/V heads at head dimension 128 (plus 64/8 heads at head dimension 64 and 4--16 query / 1--4 K/V heads for 64k--256k causal prefill), covering 6k--400k causal prefill tokens and 2k--16k chunks over 24k--224k cached tokens.

\begin{figure*}[t]
\centering
\includegraphics[width=\textwidth]{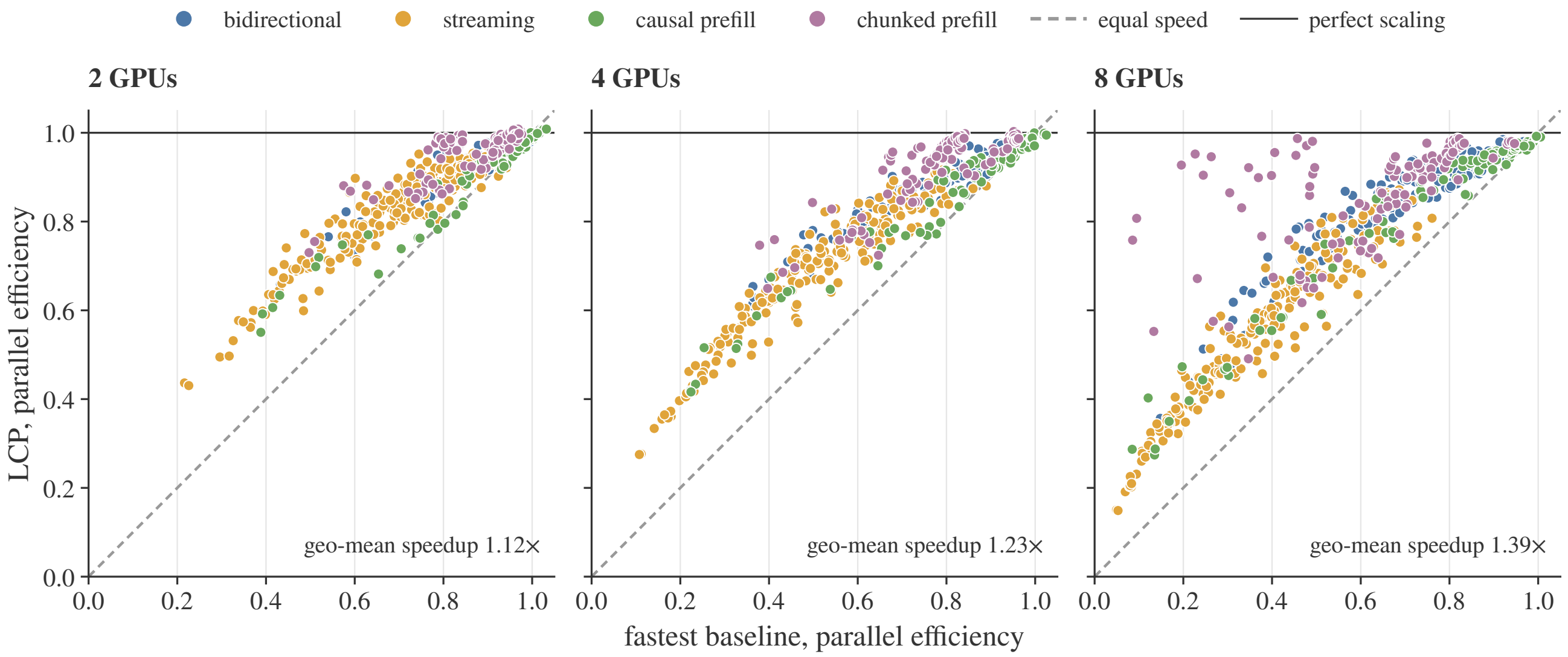}
\caption{Parallel efficiency of \fcp{} ($y$-axis) versus the fastest baseline ($x$-axis) across all benchmarked shapes. Points above the dashed diagonal indicate shapes where \fcp{} is faster.}
\label{fig:ceiling}
\end{figure*}

Figure~\ref{fig:ceiling} compares the parallel efficiency of \fcp{} against the fastest baseline across all shapes, showing that \fcp{}'s advantage widens with GPU count.

\section{Memory ordering}
\label{sec:memorder}

All flags and counters use system-scope operations (\S\ref{sec:bg-nvlink}). For a unicast Q block, the sender increments the flag with a release reduction (\texttt{red.release.sys}). For multicast Q blocks in pass-Q, the sender issues one system-scope fence (\texttt{fence.acq\_rel.sys}) followed by relaxed reductions on all $N$ peers. A K or V block also increments the receiver's count of received blocks, using one \texttt{fence.acq\_rel.sys} followed by two relaxed reductions. When a softmax or correction warp copies a block, the communication warp increments its flag after a barrier and a fence. The load warp waits with acquire loads (\texttt{ld.acquire.sys}) and then issues \texttt{fence.proxy.async.global}, because TMA reads memory through the async proxy. Once all K and V blocks of the call have arrived, the load warp issues one final \texttt{fence.proxy.async.global} and skips the remaining waits. Before adding its share to the output counters, a CTA issues a system-scope fence.

\section{Copy engines}
\label{sec:ce}

Copy engines are direct memory access (DMA) units that move data between GPUs without using SMs. TensorRT-LLM's asynchronous Ulysses and fast-ulysses use them. We measure their costs on B200 and compare \fcp{} with the fastest copy-engine design we could build.

\textbf{Copy cost.} Table~\ref{tab:ce-size} gives the bandwidth of back-to-back copies from one GPU to a peer. Each copy has a fixed cost of about 4.5\,\textmu s. Up to 256\,KiB, a copy takes the same time whatever its size. A block of \fcp{}, 128 rows of one head in BF16, is 32\,KiB and would move at 7\,GB/s. Copies need several megabytes to approach the link bandwidth.

\textbf{CUDA streams.} A GPU sends to all of its peers, and copies on separate CUDA streams might run in parallel and raise the total bandwidth. They do not. With copies to three peers on three streams, a GPU sends about 600\,GB/s in total, the same as with one stream. The fixed cost of 4.5\,\textmu s per copy does not overlap across streams either. The copies of one GPU run one at a time.

\begin{table}[t]
\centering
\small
\caption{Time and bandwidth of copy-engine copies from one B200 to a peer, back to back on one stream.}
\label{tab:ce-size}
\begin{tabular}{rrr}
\toprule
Size & \textmu s per copy & GB/s \\
\midrule
32\,KiB & 4.5 & 7 \\
256\,KiB & 4.5 & 58 \\
1\,MiB & 6.2 & 169 \\
4\,MiB & 12.3 & 342 \\
16\,MiB & 32.4 & 517 \\
64\,MiB & 109.3 & 614 \\
\bottomrule
\end{tabular}
\end{table}

\textbf{Signaling.} A kernel on the receiving GPU must know when a copy has completed. With copy engines, the sending stream writes a flag into the receiver's memory after the copy. We timed a round trip: one GPU sends 64\,KiB and a flag, and a kernel on the peer sees the flag and acknowledges it. This takes 15.4\,\textmu s with a copy engine and 7.1\,\textmu s with SM stores and system-scope flags.

\textbf{Contention.} Copy engines do not use SMs. This makes them attractive for communication during attention, but only if they do not slow the attention kernel in other ways. A copy reads and writes HBM, which the attention kernel also uses to load Q, K and V. We checked whether copies slow attention that runs at the same time. On 4 GPUs, FA4 takes 2.39\,ms with or without each GPU copying to its three peers at the same time. HBM contention is negligible; the bottleneck is the fixed 4.5\,\textmu s launch overhead per copy.

\begin{algorithm}[t]
\caption{CE-\fcp{}. Copy engines send the inputs. Everything else is the same as in \fcp{}.}
\label{alg:ce}
\begin{algorithmic}[1]
\ROLE{Host}
\STATE replay a CUDA graph on side streams:
\STATE \quad for each peer $p$ and each chunk $c$ of rows:
\STATE \quad\quad 2D copy of Q for $p$'s heads into $p$'s buffer
\STATE \quad\quad write flag$_p$[Q, this GPU, $c$] $\gets 1$
\STATE \quad\quad 2D copies of K and V for $p$'s heads
\STATE \quad\quad write flag$_p$[K/V, this GPU, $c$] $\gets 1$
\STATE copy the GPU's own Q, K and V slices with SMs
\STATE launch the attention kernel
\ROLE{Load warp, before rows of chunk $c$ from GPU $q$}
\STATE wait until flag[tensor, $q$, $c$] $= 1$, then proxy fence
\STATE TMA load the blocks from $q$ \COMMENT{FA4}
\ROLE{Correction warps}
\STATE store O tiles to their owners with SMs \COMMENT{as \fcp{}}
\ROLE{Host, after the kernel}
\STATE reset the flags of this buffer slot
\end{algorithmic}
\end{algorithm}

\textbf{CE-\fcp{}.} To test whether copy engines can match \fcp{}, we built CE-\fcp{} (Algorithm~\ref{alg:ce}). It keeps everything from \fcp{} except the input sends. Copy engines send Q, K and V instead of the communication warps. Each row of Q, K and V holds all heads, and a peer needs only its own heads. These are strided in memory. One 2D copy (\texttt{cudaMemcpy2DAsync}) moves them from all rows of a chunk. The load warp waits on flags written by the copy streams, and output tiles are still stored to their owners by SMs. We tuned the copy size (whole slices down to 512 rows), copies per head, 1 to 7 CUDA streams and the order of Q and K/V. Table~\ref{tab:ce} compares it with \fcp{} on 8 GPUs at 1350\,MHz (from a standalone benchmark run, within 0.02\,ms of \S\ref{sec:feeds}). The best configuration gives outputs that are bit for bit identical to those of \fcp{}.

\begin{table}[t]
\centering
\small
\caption{Latency per call (ms) on 8 GPUs for bidirectional (40 heads, 32{,}760 tokens) and streaming (40 heads, 3{,}600 new tokens, 43{,}200 keys) attention. \fcp{} Uly$\times$PQ uses $u=4$ on bidirectional and $u=2$ on streaming; \fcp{} Ulysses uses a head-split KV cache on streaming.}
\label{tab:ce}
\begin{tabular}{lrr}
\toprule
 & Bidir. & Stream. \\
\midrule
FA4, no communication & 2.26 & 0.46 \\
CE-\fcp{}, 512-row copies & 3.40 & -- \\
CE-\fcp{}, 128-row copies & 6.28 & 0.80 \\
CE-\fcp{}, outputs by copy engine & 2.76 & 0.65 \\
CE-\fcp{}, best & 2.65 & 0.57 \\
\fcp{} Ulysses & 2.48 & \textbf{0.53} \\
\fcp{} Uly$\times$PQ & \textbf{2.37} & 0.63 \\
\bottomrule
\end{tabular}
\end{table}

\textbf{Why \fcp{} is faster.} With all inputs pre-loaded, CE-\fcp{} and \fcp{} run at nearly the same kernel speed, so the gap comes from waiting on transfers. On the bidirectional call, coarse 2D copies run sequentially over NVLink and delay the start of attention, whereas shrinking the copy size hits the per-copy launch overhead (Table~\ref{tab:ce}); returning outputs via copy engines adds further latency. \fcp{} avoids this by pushing 32\,KiB blocks from the communication warp once ready so attention starts once a peer's blocks arrive. Although CE-\fcp{} outperforms both TensorRT-LLM's asynchronous Ulysses and fast-ulysses, it remains 6.9\% slower than \fcp{} Ulysses on bidirectional attention and 9.1\% slower on streaming.

\section{ParallelKittens on B200}
\label{sec:pk}

ParallelKittens (ThunderKittens commit \texttt{67845f5}) targets Hopper for its ring attention kernel, which does not build on B200. Its Ulysses implementation runs on B200 by wrapping FA4 with custom all-to-all kernels for QKV and O.

\textbf{Constraints.} The Ulysses all-to-all kernel operates on $16 \times 128$ (heads $\times$ dimension) tiles with a compile-time GPU count. After building and verifying it against single-GPU attention, we found it requires head dimension 128 and a multiple of 16 heads per GPU (e.g., 32 or 64 heads on 2 GPUs, 64 on 4, and 128 on 8); other shapes fail with a CUDA invalid-argument error.

\textbf{Results.} Among the main-paper shapes, only the 32-head 2-GPU bidirectional and streaming cases satisfy these constraints, where \fcp{} achieves a median speedup of $1.17\times$ (within 1.2\% on the slowest bidirectional shape). Table~\ref{tab:pk} extends the comparison to wider shapes across 480p and 720p bidirectional clips (7.8k--47k tokens) and 1-frame streaming windows (4.7k--43k keys).

\begin{table}[t]
\centering
\small
\caption{Speedup of \fcp{} over ParallelKittens. Each row gives the geometric mean and the range over its shapes.}
\label{tab:pk}
\begin{tabular}{rrlr}
\toprule
GPUs & Heads & & Speedup \\
\midrule
2 & 64 & bidir. & 1.08 (1.01--1.20) \\
2 & 64 & stream. & 1.43 (1.26--1.58) \\
4 & 64 & bidir. & 1.16 (1.05--1.40) \\
4 & 64 & stream. & 1.60 (1.44--1.82) \\
8 & 128 & bidir. & 1.19 (1.08--1.44) \\
8 & 128 & stream. & 1.54 (1.43--1.69) \\
\bottomrule
\end{tabular}
\end{table}

\section{FA4 on CUDA 13}
\label{sec:fa4-cu13}

FA4 is written in CuTe DSL, which ships compiler builds for CUDA 12 and CUDA 13 and automatically loads the newest build supported by the driver (CUDA 13 in our setup). We use FA4 4.0.0b32 (commit \texttt{d15f153}) with CuTe DSL 4.7.0.

\textbf{Regression.} Table~\ref{tab:cu13} compares FA4 on one B200 across CUDA 12 and CUDA 13. With CUDA 13, head dimension 128 is 2--4\% faster, whereas head dimension 64 is 19--23\% slower.

\textbf{Cause.} For each tile of keys, the softmax warps exponentiate attention scores $S = QK^\top$ into probabilities $P$ and store $P$ into tensor memory in chunks before the $PV$ multiply can start. Although both CUDA builds emit the same PTX, the CUDA 13 assembler defers those tensor-memory stores until nearly all exponentials finish, delaying $PV$ and stalling the softmax warps on the next tile of $S$.

\textbf{Fix.} For head dimensions below 96, we compute the exponentials for each chunk of $P$ immediately before storing that chunk (Figure~\ref{fig:cu13-diff}). This restores interleaved scheduling under CUDA 13, bringing head dimension 64 within 2\% of CUDA 12 with unchanged numerical accuracy, while leaving head dimension 128 byte-identical. We apply the same fix to \fcp{}.

\makeatletter\setlength{\@fptop}{0pt}\makeatother
\begin{table}[t]
\centering
\small
\caption{FA4 in TFLOPS on one B200, bidirectional attention with 24 heads, built with CUDA 12 and CUDA 13. Patched is the change of Figure~\ref{fig:cu13-diff}. cuDNN 9.20 is shown for reference.}
\label{tab:cu13}
\begin{tabular}{lrrrr}
\toprule
Tokens & 4k & 8k & 16k & 32k \\
\midrule
\multicolumn{5}{l}{\textit{Head dimension 64}} \\
CUDA 12 & 728 & 801 & 898 & 914 \\
CUDA 13 & 585 & 624 & 696 & 737 \\
CUDA 13, patched & 717 & 789 & 890 & 908 \\
cuDNN 9.20 & 699 & 820 & 925 & 936 \\
\midrule
\multicolumn{5}{l}{\textit{Head dimension 128}} \\
CUDA 12 & 1264 & 1341 & 1404 & 1371 \\
CUDA 13 & 1308 & 1378 & 1434 & 1410 \\
CUDA 13, patched & 1314 & 1389 & 1414 & 1415 \\
cuDNN 9.20 & 1181 & 1305 & 1422 & 1392 \\
\bottomrule
\end{tabular}
\end{table}

\begin{figure*}[p]
\begin{lstlisting}
diff --git a/flash_attn/cute/flash_fwd_sm100.py b/flash_attn/cute/flash_fwd_sm100.py
index 2f8399f..73c9b03 100644
--- a/flash_attn/cute/flash_fwd_sm100.py
+++ b/flash_attn/cute/flash_fwd_sm100.py
@@ -366,6 +366,7 @@ class FlashAttentionForwardSm100:
         self._tune = _TUNING_CONFIG.get(_tune_key, {})
         if "ex2_emu_freq" in self._tune:
             self.enable_ex2_emu = self._tune["ex2_emu_freq"] > 0
+        self.fuse_exp2_p_store = self.head_dim_padded < 96
         if self.head_dim_padded < 96:
             self.num_regs_softmax = 200 if not paged_kv_non_tma else 184
             self.num_regs_correction = 64
@@ -2521,19 +2522,29 @@ class FlashAttentionForwardSm100:
         tSrP_r2t = cute.make_tensor(
             cute.recast_ptr(tSrP_r2t_f32.iterator, dtype=self.q_dtype), tSrS_t2r.layout
         )
-        # softmax.scale_apply_exp2_convert(tSrS_t2r, row_max, tSrP_r2t)
-        softmax.apply_exp2_convert(
-            tSrS_t2r,
-            tSrP_r2t,
-            ex2_emu_freq=self.ex2_emu_freq,
-            ex2_emu_start_frg=self.ex2_emu_start_frg,
-        )
-        # Sequence barrier arrive
-        if const_expr(self.s0_s1_barrier):
-            pipeline_s0_s1_sequence.sync_object_full.arrive(1 - stage, dst=None)
-        # print(tSrP_r2t_f32, tStP_r2t)
-        # cute.copy(thr_tmem_store, tSrP_r2t_f32, tStP_r2t)
-        for i in cutlass.range_constexpr(cute.size(tStP_r2t.shape[2])):
+        num_p_chunks = cute.size(tStP_r2t.shape[2])
+        frg_per_chunk = cute.size(tSrS_t2r) // 32 // num_p_chunks
+        if const_expr(not self.fuse_exp2_p_store):
+            softmax.apply_exp2_convert(
+                tSrS_t2r,
+                tSrP_r2t,
+                ex2_emu_freq=self.ex2_emu_freq,
+                ex2_emu_start_frg=self.ex2_emu_start_frg,
+            )
+            if const_expr(self.s0_s1_barrier):
+                pipeline_s0_s1_sequence.sync_object_full.arrive(1 - stage, dst=None)
+        for i in cutlass.range_constexpr(num_p_chunks):
+            if const_expr(self.fuse_exp2_p_store):
+                softmax.apply_exp2_convert(
+                    tSrS_t2r,
+                    tSrP_r2t,
+                    ex2_emu_freq=self.ex2_emu_freq,
+                    ex2_emu_start_frg=self.ex2_emu_start_frg,
+                    frg_begin=i * frg_per_chunk,
+                    frg_end=(i + 1) * frg_per_chunk,
+                )
+                if const_expr(self.s0_s1_barrier and i + 1 == num_p_chunks):
+                    pipeline_s0_s1_sequence.sync_object_full.arrive(1 - stage, dst=None)
             cute.copy(thr_tmem_store, tSrP_r2t_f32[None, None, i], tStP_r2t[None, None, i])
             if const_expr(self.split_P_arrive > 0):
                 split_P_arrive_idx = cute.size(tStP_r2t.shape[2]) * self.split_P_arrive // self.n_block_size
diff --git a/flash_attn/cute/softmax.py b/flash_attn/cute/softmax.py
index 39ff948..ca161d8 100644
--- a/flash_attn/cute/softmax.py
+++ b/flash_attn/cute/softmax.py
@@ -425,6 +425,8 @@ class SoftmaxSm100(Softmax):
         ex2_emu_freq: cutlass.Constexpr[int] = 0,
         ex2_emu_res: cutlass.Constexpr[int] = 4,
         ex2_emu_start_frg: cutlass.Constexpr[int] = 0,
+        frg_begin: cutlass.Constexpr[int] = 0,
+        frg_end: cutlass.Constexpr[int] = -1,
     ):
         assert cute.size(acc_S_row.shape) % 2 == 0, "acc_S_row must have an even number of elements"
         frg_tile = 32
@@ -435,7 +437,7 @@ class SoftmaxSm100(Softmax):
         acc_S_row_converted_frg = cute.logical_divide(
             acc_S_row_converted, cute.make_layout(frg_tile)
         )
-        for j in cutlass.range_constexpr(frg_cnt):
+        for j in cutlass.range_constexpr(frg_begin, frg_cnt if frg_end < 0 else frg_end):
             for k in cutlass.range_constexpr(0, cute.size(acc_S_row_frg, mode=[0]), 2):
                 # acc_S_row_frg[k, j] = cute.math.exp2(acc_S_row_frg[k, j], fastmath=True)
                 # acc_S_row_frg[k + 1, j] = cute.math.exp2(acc_S_row_frg[k + 1, j], fastmath=True)
\end{lstlisting}
\caption{The change to FA4 4.0.0b32 (flash-attention commit \texttt{d15f153}). For head dimensions below 96, it computes the exponentials of each chunk of $P$ just before storing that chunk.}
\label{fig:cu13-diff}
\end{figure*}

\end{document}